\documentclass[11pt]{article}
\usepackage{graphics}
\usepackage{theorem}
\usepackage{latexsym}
\usepackage{amsfonts}
\usepackage{amssymb}
\usepackage{amsmath}
\usepackage{natbib}
\usepackage{url}
\theoremstyle{break}

\newtheorem{Theorem}{Theorem}[section]
\newtheorem{Definition}{Definition}[section]

\newtheorem{Proposition}{Proposition}[section]
\newtheorem{Remark}{Remark}[section]
\newtheorem{Lemma}{Lemma}[section]
\newtheorem{Assumption}{Assumption}[section]
\newtheorem{Corollary}{Corollary}[section]

\numberwithin{equation}{section}
\title{Semiparametric Efficiency Bounds for Moment Restriction Models with Time Series Observations}
\author{Naoya Sueishi\footnote{Email: sueishi@econ.kobe-u.ac.jp. This work was supported in part by JSPS KAKENHI Grant-in-Aid for Scientific Research (C) (Grant Number JP21K01427) and the JSPS Invitational Fellowships for Research in Japan.} \\ Kobe University}

\date{\today}
\begin{document}
\maketitle

\abstract{A longstanding question in time series econometrics is whether estimators outside the GMM class can achieve greater precision than the optimally weighted GMM estimator under unconditional moment restrictions. We derive convolution and local asymptotic minimax lower bounds from strongly mixing stationary time series experiments without imposing a specific dynamic model. Our main contribution is a method for constructing explicit local alternatives that are contiguous to the baseline, satisfy the moment restrictions, and preserve stationarity. These alternatives yield a convolution bound for estimators that are regular along them and a local asymptotic minimax lower bound for arbitrary estimator sequences. The Gaussian benchmark underlying both bounds has the same covariance matrix as the asymptotic distribution of the optimally weighted GMM estimator. We also establish sharpness of these bounds within a class of moment-compatible families of stationary processes whose induced experiments are locally asymptotically normal. Within these families, estimators that admit the efficient asymptotic linear representation attain the bounds.}

\newpage

\section{Introduction}

Moment restrictions provide a common framework for estimation without fully specifying the data distribution. For time series observations, weighting GMM by the inverse long-run covariance matrix of the moments minimizes asymptotic covariance within the GMM class \citep{hansen1982large}. A central question is whether estimators outside this class can exploit serial dependence to achieve greater precision under the same unconditional moment restrictions. 
We derive convolution and local asymptotic minimax (LAM) lower bounds from strongly mixing stationary time series experiments that are locally asymptotically normal (LAN) and satisfy the moment restrictions, without imposing a specific dynamic model. The Gaussian benchmark underlying both bounds has the same covariance matrix as the asymptotic distribution of the optimally weighted GMM estimator.

Deriving efficiency bounds requires analyzing contiguous local alternatives and their likelihood ratios (e.g., \citealt{van_wel1996}). Many existing studies of semiparametric time series models specify a dynamic structure, such as an ARMA model, and treat the innovation distribution as an infinite-dimensional nuisance parameter. Such a structure often allows likelihood ratio methods developed for i.i.d. observations to be adapted to dependent data. A Markov restriction likewise yields a transition-likelihood factorization, even when the transition law is an infinite-dimensional nuisance parameter. Unconditional moment restrictions alone, however, do not generally restrict the degree or form of serial dependence, and hence do not provide a natural conditional likelihood. Thus, we treat the stationary process law as the nuisance parameter and construct local likelihood experiments directly, without deriving them from a specified transition model. The main challenge is to preserve the moment restrictions and stationarity while retaining a tractable likelihood expansion. We develop two complementary methods to address this challenge: a block Kullback--Leibler (KL) projection and a likelihood-preserving stationarization.

The block KL projection extends the i.i.d. projection framework of \citet{sueishi2024large} to joint laws of dependent observation blocks. We first condition the block law on an event defined in terms of its normalized moment sum and then exponentially tilt the conditional law so that the expected block moment sum satisfies the moment restrictions exactly. This yields an explicit likelihood ratio whose local expansion captures serial dependence through the long-run covariance matrix of the moments. However, the projected block law need not be the marginal distribution of any stationary process, so the block experiment alone does not establish a lower bound for the stationary model.

We address this stationarity problem by embedding the projected block laws in stationary regenerative processes that satisfy the moment restrictions.
Building on the stationary regenerative construction of \citet{thorisson1992construction}, we show that the embedding preserves the LAN expansion of the tilted block experiment and yields stationary local alternatives with the same local information and an explicit likelihood expansion.

This construction yields a triangular-array LAN experiment of stationary local alternatives that perturb the finite-dimensional parameter while using the baseline process law as the fixed reference for the block KL projection. Its Gaussian limit yields a convolution bound for estimators regular along these alternatives and a LAM bound for arbitrary estimator sequences. We then establish sharpness of these bounds within a broad class of moment-compatible stationary LAN families, including families that locally perturb the nuisance process law, without attempting an exhaustive characterization of stationary local perturbations. Within this class, any estimator admitting the efficient asymptotic linear representation is regular and attains the convolution and LAM bounds. In particular, the optimally weighted GMM estimator attains these bounds whenever its usual regularity conditions yield that representation. Thus, the covariance matrix of optimally weighted GMM is an attainable efficiency bound beyond the GMM class.

\paragraph{Related literature.}

Classical GMM efficiency results concern optimality within specified classes of estimators.
For a given finite vector of moment restrictions, \citet{hansen1982large} showed that weighting by the inverse long-run covariance matrix minimizes asymptotic covariance within the corresponding GMM class.
\citet{hansen1985method} considered an infinite-dimensional class of consistent and asymptotically normal GMM estimators for stationary and ergodic processes and calculated the greatest lower bound of their asymptotic covariance matrices.
\citet{hansen1988efficiency} extended this approach to extensive classes of GMM estimators generated by multiperiod conditional moment restrictions.
These results do not, however, establish a semiparametric efficiency bound over a broader class of estimators.

In a related approach, \citet{kitamura1997empirical} used a blocking device to construct an empirical likelihood estimator for weakly dependent processes and showed that its asymptotic covariance matrix coincides with that of the optimally weighted GMM estimator.
This covariance equivalence does not establish a semiparametric efficiency bound over a broader class of estimators.
We draw on the blocking idea but use it to construct local likelihood experiments rather than an estimator.

For i.i.d. observations subject to unconditional moment restrictions, \citet{chamberlain1987asymptotic} derived a LAM bound by considering finite-support approximations to the underlying distribution.
The argument crucially relies on independence. Once the distribution of a single observation is approximated by a finite-support law, the product structure determines the sample likelihood.
For a general stationary time series, no analogous reduction follows from a finite-support marginal approximation alone.
The dependence structure remains infinite-dimensional, so extending the argument would require approximating that structure while preserving stationarity and controlling the resulting local likelihood ratios.

Many existing semiparametric LAN results for time series exploit specified dynamic structures.
\citet{drost1997adaptive} treat ARMA, TAR, and ARCH models, and \citet{koul1997efficient} treat nonlinear autoregressive models.
\citet{hallin2022center} use center-outward ranks and signs for VARMA models.
Our approach does not specify a conditional law or particular dynamics.

For general semiparametric models with non-i.i.d. observations, \citet{mcneney2000application} develop convolution results and characterize asymptotically linear efficient estimators in a LAN framework.
Applying this theory here requires formulating local experiments that preserve both stationarity and the unconditional moment restrictions, which is not immediate because the restrictions alone do not specify local likelihoods.
The block KL projection and regenerative embedding described above provide such experiments.

Semiparametric efficiency bounds have also been derived for time-series models with additional structure.
For linear time-series models, \citet{hansen1993semiparametric} derives bounds under conditional moment restrictions.
For Markov observations with conditional moment restrictions, \citet{carrasco2014asymptotic} characterize a semiparametric efficiency bound.
Other Markov-chain results leave the transition law unspecified. In this setting, \citet{greenwood1995efficiency} establish efficiency of empirical estimators for linear functionals of the invariant joint distribution, whereas \citet{kessler2001information} derive an attainable bound when the invariant distribution is parametric.
In time-series models of conditional quantiles, \citet{komunjer2010efficiency} derive a semiparametric efficiency bound.

More directly related to our setting, \citet{chen2024dark} derive semiparametric LAM efficiency bounds for Markov processes and show that the optimal-GMM covariance attains these bounds.
Their result establishes an important efficiency benchmark beyond the GMM class, using transition-likelihood factorization and martingale scores.
Our model does not posit a Markov transition kernel to perturb, so we construct the local likelihood experiment directly within the stationary moment restriction model.
In addition to LAM bounds, we obtain a convolution characterization of regular estimators and, within the specified moment-compatible LAN families, characterize regular efficient estimators by the optimal-GMM asymptotic linear representation.

\paragraph{Organization.}

Section \ref{sec:time_series} constructs stationary LAN experiments by imposing the moment restrictions on dependent blocks through a KL projection and embedding the resulting block laws in stationary regenerative processes.
Section \ref{sec:ts_bounds} derives the convolution and LAM bounds. It also gives conditions under which optimally weighted GMM attains them, first in the constructed experiment and then in broader stationary LAN families.
Section \ref{sec:ts_joint_extension} extends the analysis by giving an explicit construction of LAN families that perturb both the finite-dimensional parameter and the nuisance process law, illustrated by an overidentified Markov example.
Section \ref{sec:conclusion} concludes.
Unless otherwise stated, proofs are given in the appendices.

\paragraph{Notation.}
We write $\rightsquigarrow$ for weak convergence under the probability law specified by the context.
For finite-dimensional vectors and matrices, $\|\cdot\|$ denotes the Euclidean and Frobenius norms, respectively.
For probability laws $Q$ and $R$ on the same measurable space, $\|Q-R\|_{\mathrm{TV}}=\sup_A|Q(A)-R(A)|=\frac12\int|dQ/d\nu-dR/d\nu|\,d\nu$ denotes their total variation distance, where the supremum is over measurable sets and $\nu$ is any measure dominating both $Q$ and $R$.
For a process law $Q$ of $(Y_i)_{i\in\mathbb Z}$, the strong-mixing coefficients are
\[
\alpha_Q(r)=\sup_{s\in\mathbb Z}\ \sup_{A,B}|Q(A\cap B)-Q(A)Q(B)|,
\]
where $A\in\sigma(Y_j:j\le s)$ and $B\in\sigma(Y_j:j\ge s+r)$.

\section{Likelihood-Preserving Stationarization}\label{sec:time_series}

This section constructs stationary local alternatives that preserve the moment restrictions.
We show that the local likelihood expansion of exponentially tilted blocks is preserved under a stationary regenerative construction, providing the fixed-reference experiment used to derive the efficiency bounds in Section \ref{sec:ts_bounds}.

\subsection{Block KL Projection}\label{sec:ts_model}

Let $\mathcal H$ be the class of strictly stationary process laws $Q$ on $\mathcal Y^{\mathbb Z}$ that are strongly mixing.
Let $P\in\mathcal H$ be the true process law and let $Y_i$ be the coordinate map at time $i$.
We observe $Y_1,\ldots,Y_n$.
The parameter of interest $\theta_0\in\Theta\subseteq\mathbb{R}^p$ satisfies the moment restrictions
\[
E_P[m(Y_i,\theta_0)]=0,\qquad i\in\mathbb Z,
\]
where $m:\mathcal Y\times\Theta\to\mathbb R^l$ is a known vector-valued function with $l>p$.
Throughout the paper, $E_Q$ denotes expectation with respect to the law $Q$; the subscript $Q$ may refer to a process, block, or sample law, as indicated by context.
The model is semiparametric in the sense that the stationary process law is an infinite-dimensional nuisance parameter.

Let $P^k$ denote the joint law of $Y_1,\ldots,Y_k$ under $P$.
We define
\[
M_{k,\theta}=\sum_{i=1}^k m(Y_i,\theta).
\]
Also, for any finite index set $J\subset\mathbb Z$, we define $M_{J,\theta}=\sum_{i\in J}m(Y_i,\theta)$.
Let $\mathcal H_k$ denote the collection of $k$-observation marginals of process laws in $\mathcal H$.
For $Q^k\in\mathcal H_k$ with common one-observation marginal $Q^1$, stationarity gives $E_{Q^k}[M_{k,\theta}]=kE_{Q^1}[m(Y_1,\theta)]$.
Thus the block moment restriction $E_{Q^k}[M_{k,\theta}]=0$ is equivalent to the one-observation moment restriction $E_{Q^1}[m(Y_1,\theta)]=0$.

We first define the block KL projection.
For a probability law $F^k$ on $\mathcal Y^k$, we define
\[
\Pi_\theta(F^k)
=\arg\min_{Q\in\mathcal Q_\theta^k,\ Q\ll F^k}
\int\log\left(\frac{dQ}{dF^k}\right)dQ,
\]
where the feasible set is
\[
\mathcal Q_\theta^k=\left\{Q^k:E_{Q^k}[M_{k,\theta}]=0,\; E_{Q^k}[\|m(Y_i,\theta)\|]<\infty\text{ for each }i=1,\ldots,k\right\}.
\]
The reference $F^k$ need not be a marginal of a stationary process.

The following proposition gives conditions under which this projection exists and characterizes its density.

\begin{Proposition}\label{prop:ts_kl_projection}
Fix $k$ and $\theta$, and let $F^k$ be a reference law on $\mathcal Y^k$.
Suppose that:
\begin{enumerate}
\renewcommand{\labelenumi}{(\roman{enumi})}
\item the function
\[
\lambda\mapsto E_{F^k}[\exp(\lambda'M_{k,\theta})]
\]
has a minimizer $\lambda_F^k(\theta)$ in the interior of its domain of finiteness;
\item for each $i=1,\ldots,k$,
\[
E_{F^k}\!\left[\|m(Y_i,\theta)\|
\exp(\lambda_F^k(\theta)'M_{k,\theta})\right]<\infty.
\]
\end{enumerate}
Then $\Pi_\theta(F^k)$ exists, is unique, and satisfies
\begin{equation}\label{kl_model}
\frac{d\Pi_\theta(F^k)}{dF^k}
=\frac{\exp(\lambda_F^k(\theta)'M_{k,\theta})}
{E_{F^k}[\exp(\lambda_F^k(\theta)'M_{k,\theta})]}.
\end{equation}
\end{Proposition}

The explicit likelihood ratio \eqref{kl_model} provides a starting point for constructing LAN experiments.
Consider the local parameter value $\theta_0+h/\sqrt n$ for $h \in \mathbb{R}^p$.
Define
\[
G_0=\left.\frac{\partial E_P[m(Y_1,\theta)]}{\partial\theta'}\right|_{\theta=\theta_0}.
\]
For $F^n=P^n$, applying the implicit function theorem to the moment equation defining the tilt parameter and taking a second-order Taylor expansion of the logarithm of the normalizing constant in the denominator of \eqref{kl_model} yields the following formal expansion:
\begin{equation}\label{eq:formal_lan}
\begin{split}
\log\frac{d\Pi_{\theta_0+h/\sqrt n}(P^n)}{dP^n}
\approx{}&-h'G_0'\Sigma_{\theta_0}^{-1}\frac{M_{n,\theta_0}}{\sqrt n}
-\frac{1}{2}h'I_{\theta_0}h,
\end{split}
\end{equation}
where $I_{\theta_0}=G_0'\Sigma_{\theta_0}^{-1}G_0$ and $\Sigma_{\theta_0}$ is the limiting covariance matrix of $M_{n,\theta_0}/\sqrt n$.
Thus, the inverse information matrix $I_{\theta_0}^{-1}$ coincides with the asymptotic covariance matrix of the optimally weighted GMM estimator.

This calculation suggests that $I_{\theta_0}^{-1}$ is a candidate efficiency bound, but the formal expansion alone does not establish it.
Two technical problems prevent a direct treatment of the block projection.
First, the normalizing constant in the denominator of \eqref{kl_model} may be infinite, especially when the moment functions have heavy tails.
In that case, the exponential tilt does not define a probability law.
Second, even if $F^k$ is the $k$-observation marginal of a stationary process, its finite-block projection need not satisfy the consistency restrictions required of such a marginal.

We address the first problem by conditioning the reference block law on an event before projecting it. Let $A$ be an event that bounds the normalized moment sums entering the exponential tilt.
Taking $F^k=P^k(\,\cdot\mid A)$ in Proposition \ref{prop:ts_kl_projection}, we obtain the projected law $\Pi_\theta(P^k(\cdot\mid A))$, whose density with respect to the original block law $P^k$ satisfies
\[
\frac{d\Pi_\theta(P^k(\cdot\mid A))}{dP^k}
\propto
\exp\!\left(u'\frac{M_{k,\theta}}{\sqrt n}\right)
\mathbf 1_A.
\]
Here, $u=\sqrt n\,\lambda_{P^k(\cdot\mid A)}^k(\theta)$ is the rescaled tilt multiplier.
On $A$, the statistic in the exponential is bounded, so its normalizer and derivatives are finite.
Because $\Pi_\theta(P^k(\cdot\mid A))$ is the KL projection onto the set of laws satisfying the moment restriction, it satisfies $E_{\Pi_\theta(P^k(\cdot\mid A))}[M_{k,\theta}]=0$ exactly. The first-order condition for the exponential-tilt parameter characterizes the multiplier in its density.
The resulting projected law for $k=n$ admits a rigorous version of the formal LAN expansion in \eqref{eq:formal_lan}.
The precise conditioning event and resulting block laws are given in Section \ref{sec:ts_fixed_experiment}.

\subsection{Stationarization and Likelihood Transfer}\label{sec:ts_construction}

The block projection $\Pi_\theta(P^k(\cdot\mid A))$ satisfies the moment restrictions exactly but need not be the marginal distribution of a stationary process.
We apply the stationary regenerative construction of \citet{thorisson1992construction} to embed a suitable pair of such projections in a stationary process while preserving the likelihood expansion on the observed sample.

Fix $\theta\in\Theta$ and an integer $q\ge2$. Let $Q^k$ be a block law on $\mathcal Y^k$ for $k=q, q+1$. We assume that the individual moments are integrable under $Q^k$ and that $E_{Q^k}[M_{k,\theta}]=0$.
In the application below, these laws are projections of blocks of lengths $q$ and $q+1$, conditioned on cutoff events.
The construction proceeds in two steps.
\begin{enumerate}
\item Choose the block containing time $1$.
Select its length $k\in\{q,q+1\}$ with probability $k/(2q+1)$ and choose the position of time $1$ uniformly among its $k$ positions.
Draw an ordered vector from $Q^k$ and place it so that the selected coordinate is assigned to time $1$.
\item From the two ends of this block, concatenate independent blocks to the left and right.
For each surrounding block, choose $k\in\{q,q+1\}$ with equal probabilities and draw its observations jointly from $Q^k$.
\end{enumerate}
We denote the resulting process law by
\begin{equation}\label{eq:ts_regenerative_process}
R_{q,\theta}:=\operatorname{Reg}(Q^q,Q^{q+1}).
\end{equation}

Step 1 initializes the process in equilibrium, which makes the concatenated process strictly stationary rather than starting it at a block boundary.
A single block length $q$ suffices for stationarity and exact moment preservation. To obtain geometric strong mixing, we use the two block lengths $q$ and $q+1$.

The following lemma states the properties of this construction.

\begin{Lemma}\label{lemma:ts_stationarization}
Suppose that $Q^k$ has integrable individual moments and satisfies $E_{Q^k}[M_{k,\theta}]=0$ for $k=q,q+1$.
Then the process law $R_{q,\theta}$ defined in \eqref{eq:ts_regenerative_process} is strictly stationary, has consistent finite-dimensional marginals, and satisfies
\begin{equation*}
E_{R_{q,\theta}}[m(Y_i,\theta)]
=\frac{E_{Q^q}[M_{q,\theta}]
+E_{Q^{q+1}}[M_{q+1,\theta}]}{2q+1}=0
\end{equation*}
for every $i\in\mathbb Z$.
Moreover, for each fixed $q$ and each fixed pair of cycle laws $(Q^q,Q^{q+1})$, the process is geometrically strongly mixing.
\end{Lemma}

We now apply Lemma \ref{lemma:ts_stationarization} to transfer a sequence of target block experiments to stationary experiments. Let $\{\theta_n\}\subset\Theta$ be parameter values at which the moment restrictions are imposed, and choose integers $q_n\ge n$. For each $k\in\{n,q_n,q_n+1\}$, let $Q_n^k$ be a probability law on $\mathcal Y^k$ with integrable individual moments satisfying $E_{Q_n^k}[M_{k,\theta_n}]=0$.
We use $Q_n^{q_n}$ and $Q_n^{q_n+1}$ as the cycle laws to define $R_n:=R_{q_n,\theta_n}$ by \eqref{eq:ts_regenerative_process}. By Lemma \ref{lemma:ts_stationarization}, $R_n$ is stationary, geometrically strongly mixing, and satisfies the exact moment restriction at $\theta_n$.
The following theorem gives sufficient conditions under which the length-$n$ marginal of $R_n$ preserves the likelihood expansion of $Q_n^n$.

\begin{Theorem}[Likelihood-Ratio Transfer under Stationarization]\label{thm:stationarization_transfer}
Let $R_n^n$ denote the length-$n$ marginal of $R_n$, and suppose that $q_n/n\to\infty$. For $k\in\{q_n,q_n+1\}$ and $1\le j\le k-n+1$, let $(Q_n^k)^{j:j+n-1}$ denote the marginal law under $Q_n^k$ of coordinates $j,\ldots,j+n-1$. Suppose that the average total-variation discrepancy satisfies
\begin{equation}\label{eq:ts_stationarization_interior_stability}
\delta_n:=
\frac{1}{2q_n-2n+3}
\sum_{k\in\{q_n,q_n+1\}}
\sum_{j=1}^{k-n+1}
\left\|(Q_n^k)^{j:j+n-1}
-Q_n^n\right\|_{\mathrm{TV}}\to0.
\end{equation}
Suppose also that $Q_n^n\ll P^n$ and that $Q_n^n$ and $P^n$ are mutually contiguous.
Then $R_n^n$ and $P^n$ are mutually contiguous, and
\[
\log\left(\frac{dR_n^{n,ac}/dP^n}{dQ_n^n/dP^n}\right)=o_{P^n}(1),
\]
where $R_n^{n,ac}$ is the absolutely continuous component of $R_n^n$ relative to $P^n$.
\end{Theorem}

The theorem establishes mutual contiguity and an asymptotically negligible difference between the log-likelihood ratios of $R_n^n$ and $Q_n^n$ relative to $P^n$. This comparison implies that any LAN expansion of $Q_n^n$ relative to $P^n$ is inherited by $R_n^n$. The ratio in the theorem may be assigned arbitrary values on sets where it is undefined, since those sets have $P^n$-probability tending to zero.

\begin{figure}[htbp]
\centering
\caption{Two Sources of Approximation Error in Stationarization}
\label{fig:ts_stationarization_transfer}
\vspace{6pt}
\setlength{\unitlength}{1pt}
\begin{picture}(430,170)
\put(32,157){\makebox(0,0)[l]{\small (a) Window contained in one block}}
\put(32,125){\framebox(122,24){\small $Q_n^{k_1}$}}
\put(154,125){\framebox(122,24){\small $Q_n^{k_2}$}}
\put(276,125){\framebox(122,24){\small $Q_n^{k_3}$}}
\put(17,137){\makebox(0,0){$\cdots$}}
\put(413,137){\makebox(0,0){$\cdots$}}
\put(66,119){\line(0,1){6}}
\put(112,119){\line(0,1){6}}
\put(225,113){\makebox(0,0)[l]{\small Compared with $Q_n^n$}}
\put(225,95){\makebox(0,0)[l]{\small Average interior discrepancy: $\delta_n$}}
\put(32,72){\makebox(0,0)[l]{\small (b) Window crossing a block boundary}}
\put(32,40){\framebox(122,24){\small $Q_n^{k_1}$}}
\put(154,40){\framebox(122,24){\small $Q_n^{k_2}$}}
\put(276,40){\framebox(122,24){\small $Q_n^{k_3}$}}
\put(17,52){\makebox(0,0){$\cdots$}}
\put(413,52){\makebox(0,0){$\cdots$}}
\put(131,34){\line(0,1){6}}
\put(177,34){\line(0,1){6}}
\put(154,40){\line(0,-1){6}}
\put(225,35){\makebox(0,0)[l]{\small Probability that the window}}
\put(225,17){\makebox(0,0)[l]{\small crosses a boundary: at most $\dfrac{n-1}{q_n+1/2}$}}
\thicklines
\put(66,107){\framebox(46,12){\small $n$}}
\put(131,22){\framebox(46,12){\small $n$}}
\end{picture}
\par\smallskip
\parbox{\linewidth}{\small Block lengths satisfy $k_j\in\{q_n,q_n+1\}$; thick boxes mark length-$n$ windows. The unconditional observation-window law $R_n^n$ combines cases (a) and (b).\par}
\end{figure}
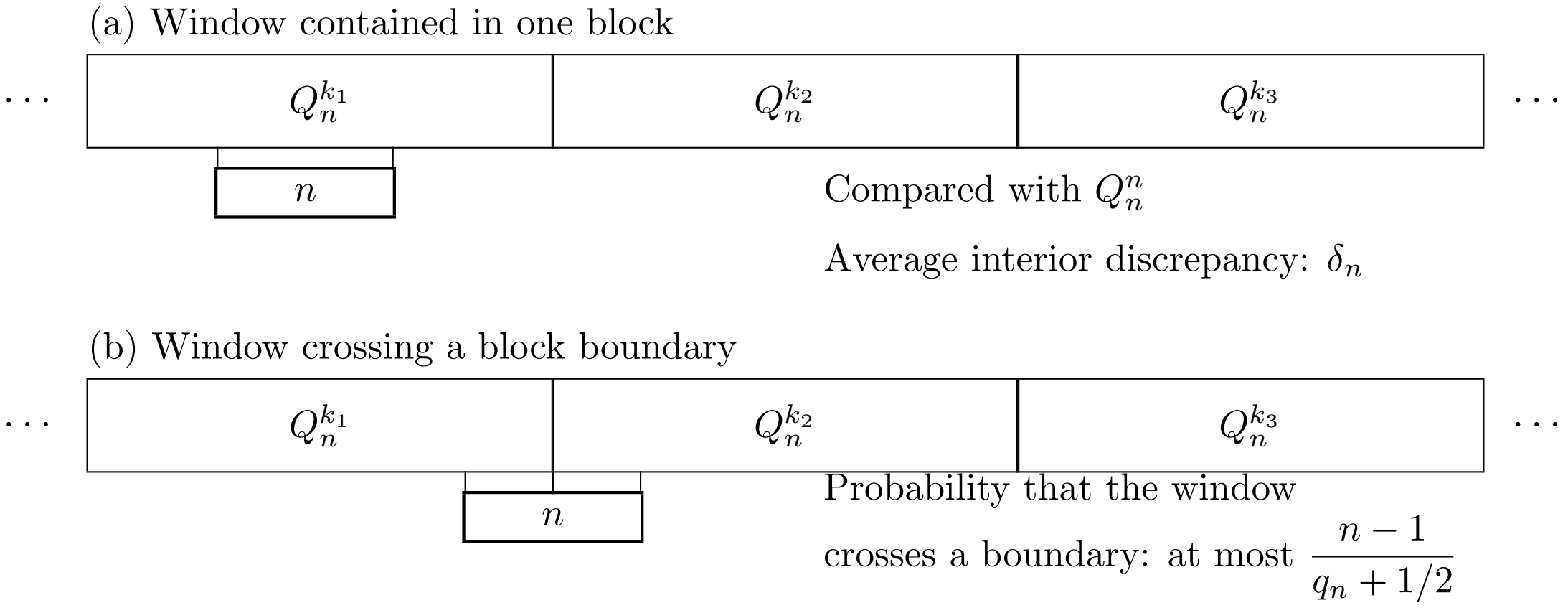

To prove Theorem \ref{thm:stationarization_transfer}, we show that the stationary sample law $R_n^n$ approaches the target law $Q_n^n$ in total variation. This approximation has two sources of error, as illustrated in Figure \ref{fig:ts_stationarization_transfer}. First, even when the observation window lies entirely within one cycle, its length-$n$ marginal under $Q_n^k$ may differ from the target law $Q_n^n$. The condition $\delta_n\to0$ requires the average total-variation distance over these within-cycle windows to vanish. Second, the window may cross a regenerative boundary. Since the cycle lengths are $q_n$ and $q_n+1$, the probability of this event is at most $(n-1)/(q_n+1/2)$, which vanishes as $q_n/n\to\infty$.

Theorem \ref{thm:stationarization_transfer} does not require the target law $Q_n^n$ or the cycle laws $Q_n^{q_n}$ and $Q_n^{q_n+1}$ to be obtained by KL projection. It applies to any such block laws satisfying the exact moment restrictions and condition \eqref{eq:ts_stationarization_interior_stability}.

\subsection{Stationary LAN with a Fixed Reference Law}\label{sec:ts_fixed_experiment}

This subsection combines a bounded KL projection, obtained by conditioning on cutoff events, with a regenerative embedding to construct stationary local alternatives that satisfy the moment restrictions and preserve the LAN expansion of the block experiment.

We first establish LAN for a bounded KL projection on a block of length $n$.
Let $\theta_n=\theta_0 + h/\sqrt{n}$ for $h \in \mathbb{R}^p$.
For a cutoff $K>0$, define the event:
\[
A_{n,h}^K=\left\{\left\| \frac{M_{n,\theta_n}}{\sqrt n} \right\|\le K\right\}.
\]
Write $Q_{n,h}^K=\Pi_{\theta_n}(P^n(\cdot\mid A_{n,h}^K))$.
We impose the following conditions to derive a local asymptotic expansion of the likelihood ratio of the projected alternatives relative to $P^n$.

\begin{Assumption}\label{assumption:ts_local}
\begin{enumerate}
\renewcommand{\labelenumi}{(\roman{enumi})}
\item The map $\theta\mapsto E_P[m(Y_1,\theta)]$ is differentiable at $\theta_0$, with derivative matrix $G_0$ of full column rank.
\item The strong-mixing coefficients satisfy $\alpha_P(r)\to0$ as $r\to\infty$. Moreover, under $P^n$,
\begin{equation}\label{eq:ts_cell_clt}
\frac{M_{n,\theta_0}}{\sqrt n}\rightsquigarrow N(0,\Sigma_{\theta_0}),
\qquad
E_{P^n}\left[\frac{M_{n,\theta_0}M_{n,\theta_0}'}{n}\right]
\to \Sigma_{\theta_0}
\end{equation}
for some positive definite matrix $\Sigma_{\theta_0}$.
\item For every fixed $h\in\mathbb R^p$,
\[
\frac{M_{n,\theta_n}-M_{n,\theta_0}}{\sqrt n}
=G_0h+o_{P^n}(1).
\]

\item $E_P[\|m(Y_1,\theta_0)\|^2]<\infty$ and $\sup_{\theta\in U}E_P[\|m(Y_1,\theta)\|]<\infty$ for some neighborhood $U$ of $\theta_0$.

\end{enumerate}
\end{Assumption}

Assumption \ref{assumption:ts_local} (ii) states the CLT and second-moment convergence at a high level. Standard sufficient moment and mixing conditions for the strong-mixing CLT are given, for example, in \citet{davidson1994stochastic}.

\begin{Lemma}\label{lemma:ts_short_lan}
Suppose Assumption \ref{assumption:ts_local} holds.
Then, for every fixed $h \in \mathbb{R}^p$, there exists a sequence of cutoffs $K_n(h)\to\infty$ such that $Q_{n,h}:=Q_{n,h}^{K_n(h)}$ satisfies
\begin{equation}\label{eq:ts_cell_short_lan}
\log\frac{dQ_{n,h}}{dP^n}
=h'\Delta_{n,\theta_0} - \frac{1}{2}h'I_{\theta_0}h+o_{P^n}(1),
\end{equation}
where
\begin{equation*}
\Delta_{n,\theta_0}=-G_0'\Sigma_{\theta_0}^{-1}
\frac{M_{n,\theta_0}}{\sqrt n} \quad \text{and} \quad
I_{\theta_0}=G_0'\Sigma_{\theta_0}^{-1}G_0.
\end{equation*}
Under $P^n$, $\Delta_{n,\theta_0}\rightsquigarrow N(0,I_{\theta_0})$.
Moreover, $Q_{n,h}$ and $P^n$ are mutually contiguous.
\end{Lemma}

Lemma \ref{lemma:ts_short_lan} gives a LAN expansion for $Q_{n,h}$, but $Q_{n,h}$ need not be the marginal distribution of a stationary process. Thus, this block-level result alone does not yield convolution or LAM bounds for the stationary model. We next embed the block experiment in stationary alternatives while preserving the LAN expansion \eqref{eq:ts_cell_short_lan}.

To stationarize the block experiment, we apply the bounded KL projection to longer blocks. Let $a_n$ be a positive integer sequence with $a_n\to\infty$, and set $q_n=na_n$.
For $k=na_n$, divide the block into $a_n$ cells of length $n$; for $k=na_n+1$, let the first $a_n-1$ cells have length $n$ and the last have length $n+1$. Denote their index sets by $W_1,\ldots,W_{a_n}$. For a cutoff $K>0$, define:
\begin{equation*}
A_{k,n,h}^{K}=\bigcap_{v=1}^{a_n}\left\{\left\|\frac{M_{W_v,\theta_n}}{\sqrt n}\right\|\le K\right\}.
\end{equation*}
Let $Q_{k,n,h}^{K}=\Pi_{\theta_n}(P^k(\cdot\mid A_{k,n,h}^{K}))$.
Then we have
\begin{equation}\label{eq:ts_cell_law}
\frac{dQ_{k,n,h}^{K}}{dP^k}\propto
\exp\left({u_{k,n,h}^{K}}'\frac{M_{k,\theta_n}}{\sqrt{n}} \right)
\mathbf 1_{A_{k,n,h}^{K}},
\end{equation}
where $u_{k,n,h}^{K}/\sqrt n$ is the minimizer characterized in Proposition \ref{prop:ts_kl_projection}, applied to the conditional reference law $P^k(\cdot\mid A_{k,n,h}^{K})$.

For each fixed $h\ne0$, we let both the cutoff $K_n(h)$ and the number of cells $a_n(h)$ tend to infinity sufficiently slowly so that the resulting cycle laws satisfy the interior-stability condition in Theorem \ref{thm:stationarization_transfer}, namely \eqref{eq:ts_stationarization_interior_stability}. Appendix \ref{appendix:ts_fixed_reference} gives the diagonal construction of the cutoff, cell-count, and cycle-length sequences and verifies the interior-stability condition and LAN expansion.

\begin{Theorem}[Stationary LAN with a fixed reference law]\label{thm:ts_fixed_reference}
Suppose Assumption \ref{assumption:ts_local} holds.
We define
\begin{equation*}
R_{n,h}:=
\begin{cases}
P, & h=0,\\
R_{q_n(h),\theta_n}, & h\ne0,
\end{cases}
\end{equation*}
where $R_{q_n(h),\theta_n}$ is the regenerative process in \eqref{eq:ts_regenerative_process} with cycle laws $Q_{q_n(h),n,h}^{K_n(h)}$ and $Q_{q_n(h)+1,n,h}^{K_n(h)}$. Write $\bar P_{n,h}=R_{n,h}^n$ for its first-$n$ marginal.
Then, for each $h \in \mathbb{R}^p$, there exist schedules $K_n(h)$ and $q_n(h)$ such that $\bar P_{n,h}$ and $P^n$ are mutually contiguous, and
\begin{equation*}
\log\frac{d\bar P_{n,h}^{ac}}{dP^n}
=h'\Delta_{n,\theta_0} - \frac{1}{2}h'I_{\theta_0}h+o_{P^n}(1),
\end{equation*}
with $\Delta_{n,\theta_0}$ and $I_{\theta_0}$ as defined in
Lemma \ref{lemma:ts_short_lan}. 
\end{Theorem}

Theorem \ref{thm:ts_fixed_reference} shows that the regenerative embedding yields stationary alternatives that satisfy the moment restrictions exactly while preserving the LAN expansion established in Lemma \ref{lemma:ts_short_lan}.

The stationary alternatives form a triangular array because the local parameter $\theta_n$, cutoff $K_n(h)$, and the base cycle length $q_n(h)$ depend on $n$. For every fixed finite set of directions, their LAN expansions hold jointly with the same central sequence; see Appendix \ref{appendix:ts_fixed_reference}. This sequence-based LAN formulation follows the non-i.i.d. framework of \citet{mcneney2000application}.

At finite $n$, the projected block law $Q_{n,h}$ and the stationary marginal $\bar P_{n,h}$ need not have the same support as the baseline law $P^n$, but these support differences are asymptotically negligible. The projected block law $Q_{n,h}$ assigns zero probability outside the cutoff event $A_{n,h}^{K_n(h)}$, whose complement has probability tending to zero under $P^n$. For $h\ne0$, the stationary marginal $\bar P_{n,h}$ may have a component singular with respect to $P^n$. By the cycle-join bound, the mass of this component is at most $(n-1)/(q_n(h)+1/2)\to0$.

\section{Efficiency Bounds and Attainment}\label{sec:ts_bounds}

The preceding section constructs the stationary alternatives used to derive the efficiency bounds. We first use Theorem \ref{thm:ts_fixed_reference} to establish the convolution and LAM bounds and characterize attainment in this fixed-reference experiment. We then extend these results to maintained moment-compatible LAN families.

\subsection{Bounds and attainment in the fixed-reference experiment}\label{sec:ts_fixed_bounds}

To formulate the efficiency bounds, we first need to define the parameter under local alternatives.
We take it to be the locally identified root of the moment restrictions, which requires the following condition.

\begin{Assumption}\label{assumption:ts_identification}
\begin{enumerate}
\renewcommand{\labelenumi}{(\roman{enumi})}
\item There is an open neighborhood $\Theta_0\subset\Theta$ of $\theta_0$ on which
$E_P[m(Y_1,\theta)]=0$ has the unique solution $\theta=\theta_0$.
\item For every local alternative sequence $Q_n$ considered in this section, the moment equation under the first marginal of $Q_n$ has a unique solution in $\Theta_0$ for all sufficiently large $n$.
\end{enumerate}
\end{Assumption}

We write $\psi(Q_n)$ for this unique root, defined from the first marginal of $Q_n$; for stationary laws, any coordinate marginal gives the same root.
In particular, $\psi(P^n)=\theta_0$ and $\psi(\bar P_{n,h})=\theta_0+h/\sqrt n$.
Sufficient conditions for Assumption \ref{assumption:ts_identification} are given in Appendix \ref{appendix:ts_local_identification}.

The convolution bound applies to regular estimators, whereas the LAM bound applies to arbitrary estimator sequences. We therefore make explicit the regularity notion used for the convolution result.
An estimator sequence $T_n$ is said to be regular along the stationary alternatives $\bar P_{n,h}$ constructed in Theorem \ref{thm:ts_fixed_reference}, relative to the baseline $P^n$, if there exists a probability distribution $L$ such that, for every fixed $h\in\mathbb R^p$,
\[
\sqrt n(T_n-\psi(\bar P_{n,h}))\rightsquigarrow L
\]
under $\bar P_{n,h}$, where the limit distribution $L$ does not depend on $h$.
This is the sequence-based regularity notion of \citet{van_wel1996}, applied to the stationary alternatives constructed in Theorem \ref{thm:ts_fixed_reference}.
These alternatives form a triangular array and need not lie on a single smooth parametric submodel.

The efficiency bound depends jointly on the LAN information and on how the parameter changes along local directions. Parameter regularity describes this local change in the moment root.
For a LAN family $\{Q_{n,g}\}$ indexed by a normed linear space of directions and satisfying $Q_{n,0}=P^n$, the parameter functional $\psi$ is called regular relative to the family if there is a continuous linear map $g\mapsto\dot\psi(g)$ such that
\[
\sqrt n(\psi(Q_{n,g})-\psi(P^n))\to \dot\psi(g)
\]
for every fixed $g$.

In a Hilbert-indexed LAN family, continuity and linearity of $\dot\psi$ allow the Riesz representation theorem to express each coordinate of $\dot{\psi}(g)$ as
\[
\dot{\psi}_j(g)=\langle v_j,g\rangle,\qquad j=1,\ldots,p,
\]
where the inner product is the LAN information inner product and $v_j$ belongs to the Hilbert completion of the direction space.
The matrix $[\langle v_j,v_k\rangle]_{j,k=1}^p$ is the covariance of the Gaussian component in the convolution bound and of the Gaussian benchmark in the local asymptotic minimax bound.
In our fixed-reference family, $\sqrt n(\psi(\bar P_{n,h})-\theta_0)=h$ exactly, so the parameter derivative is the identity map: $\dot\psi(h)=h$.
Since $I_{\theta_0}$ is positive definite, the direction space $\mathbb R^p$ equipped with the information inner product $\langle h,\widetilde h\rangle=h^\prime I_{\theta_0}\widetilde h$ is a finite-dimensional Hilbert space.
The associated Riesz covariance matrix is $I_{\theta_0}^{-1}$.

\begin{Theorem}[Time series convolution theorem]\label{thm:ts_fixed_convolution}
Suppose the hypotheses of Theorem \ref{thm:ts_fixed_reference} and Assumption \ref{assumption:ts_identification} hold.
If $T_n$ is regular along the stationary alternatives $\{\bar P_{n,h}:h\in\mathbb R^p\}$ from Theorem \ref{thm:ts_fixed_reference}, with limiting distribution $L$, then
\[
L=N(0,I_{\theta_0}^{-1})*M
\]
for some probability distribution $M$.
\end{Theorem}

\begin{Theorem}[Time series local asymptotic minimax theorem]\label{thm:ts_fixed_lam}
Suppose the hypotheses of Theorem \ref{thm:ts_fixed_reference} and Assumption \ref{assumption:ts_identification} hold.
For every measurable estimator sequence $T_n$ and every lower semicontinuous, symmetric subconvex loss function $\ell:\mathbb R^p\to[0,\infty]$, we have
\begin{equation*}
\sup_{J}\liminf_{n\to\infty}\sup_{h\in J}
E_{\bar P_{n,h}}\!\left[\ell\!\left(\sqrt n(T_n-\psi(\bar P_{n,h}))\right)\right]
\ge\int\ell\,dN(0,I_{\theta_0}^{-1}),
\end{equation*}
where $J$ ranges over nonempty finite subsets of $\mathbb R^p$.
\end{Theorem}

Theorems \ref{thm:ts_fixed_convolution} and \ref{thm:ts_fixed_lam} follow directly from Theorem \ref{thm:ts_fixed_reference}, the parameter regularity established above, and the standard convolution and local asymptotic minimax theorems; see \cite{van_wel1996}. Thus, we omit their proofs.

The convolution theorem says that the limiting distribution of any estimator regular along the alternatives $\{\bar P_{n,h}:h\in\mathbb R^p\}$ must contain the Gaussian variation with covariance $I_{\theta_0}^{-1}$. Any additional variation appears as an independent convolution remainder.
The LAM theorem removes the regularity restriction and shows that no estimator sequence can improve on this Gaussian benchmark uniformly over finite collections of local alternatives.
The bound also coincides with the usual asymptotic covariance of optimally weighted GMM.
The outer supremum over finite sets $J$ has this finite-set interpretation: for each $J$, the theorem compares the estimator over the finitely many associated alternatives, whose likelihood expansions hold jointly.

We next characterize attainment of these bounds.
Consider an estimator with the asymptotic linear representation
\begin{equation}\label{eq:ts_gmm_linearity}
\sqrt n(T_n-\theta_0)
=I_{\theta_0}^{-1}\Delta_{n,\theta_0}+o_{P^n}(1).
\end{equation}

\begin{Corollary}\label{cor:ts_fixed_attainment}
Suppose the hypotheses of Theorem \ref{thm:ts_fixed_reference} and Assumption \ref{assumption:ts_identification} hold.
Then an estimator sequence $T_n$ is regular along $\{\bar P_{n,h}:h\in\mathbb R^p\}$ and attains the convolution bound if and only if it satisfies \eqref{eq:ts_gmm_linearity}.
It also attains the LAM bound for bounded continuous, symmetric subconvex losses in the finite-set sense.
\end{Corollary}

Sufficiency follows from Theorem \ref{thm:ts_fixed_reference} and Le Cam's third lemma. Necessity follows from the likelihood expansion and regularity, as shown in Appendix \ref{appendix:ts_universal_lan}.
Thus, whenever its usual regularity conditions yield \eqref{eq:ts_gmm_linearity}, the optimally weighted GMM estimator is efficient beyond the GMM class in the experiment generated by the stationary alternatives $\{\bar P_{n,h}:h\in\mathbb R^p\}$.
It attains the convolution bound and, for the specified losses, the finite-set LAM bound.

The lower bounds in Theorems \ref{thm:ts_fixed_convolution} and \ref{thm:ts_fixed_lam} also apply to any broader local model that contains the alternatives constructed in Theorem \ref{thm:ts_fixed_reference} and uses the same parameter functional. For the convolution bound, regularity over the broader model implies regularity along the constructed alternatives $\{\bar P_{n,h}:h\in\mathbb R^p\}$. For the LAM bound, the supremum over the broader model is at least as large as the supremum over this family. Thus, these lower bounds do not require an exhaustive characterization of stationary perturbations.

Sharpness over a broader model is a separate issue: an attaining estimator must also be regular under its additional perturbations. The constructed alternatives supply parameter-changing benchmark directions without claiming to exhaust the stationary model's local directions. The next subsection identifies conditions under which additional moment-compatible LAN directions preserve the same bound, using the moment-score orthogonality motivated by KL-projected moment models.

\begin{Remark}\label{remark:ts_truncated_risk}
Corollary \ref{cor:ts_fixed_attainment} establishes LAM attainment only for bounded losses.
The use of bounded truncations to handle unbounded losses is standard in LAM arguments (see, for instance, \citealt{lecamyang2000}).
Under the hypotheses of Corollary \ref{cor:ts_fixed_attainment}, if $T_n$ satisfies \eqref{eq:ts_gmm_linearity}, risk convergence holds for every fixed truncated quadratic loss, $\ell_c(x)=\min\{(v'x)^2,c\}$, for $v\in\mathbb R^p$ and $c>0$.
Consequently, for every nonempty finite $J\subset\mathbb R^p$, we have
\begin{equation*}
\lim_{c\to\infty}\lim_{n\to\infty}\max_{h\in J}
E_{\bar P_{n,h}} \left[\ell_c\!\left(\sqrt n\bigl(T_n-\psi(\bar P_{n,h})\bigr)\right) \right]
=v'I_{\theta_0}^{-1}v.
\end{equation*}
For each fixed $c$, the risk converges as $n\to\infty$; monotone convergence then applies as $c\to\infty$.
\end{Remark}

\subsection{Efficiency in moment-compatible LAN families}\label{sec:ts_universal_lan}

We extend the bounds established in Section \ref{sec:ts_fixed_bounds} to moment-compatible LAN families, a class of stationary LAN families denoted by $\mathfrak M_{\mathrm{MC}}(P)$. We first state the defining conditions, then give primitive conditions for the key orthogonality requirement, and finally establish the lower bounds and characterize their attainment within the class.

Let $\mathcal G_*$ be a linear subspace of a Hilbert space. For each $g\in\mathcal G_*$ and $n$, let $P^\star_{n,g}$ be the law of $(Y_1,\ldots,Y_n)$ under some strictly stationary process, with $P^\star_{n,0}=P^n$.
Write $\langle\cdot,\cdot\rangle_{\mathcal G_*}$ for the inner product inherited by $\mathcal G_*$ from the Hilbert space containing it. 
Suppose that the family is LAN with a central process $\Delta_{n,g}$ that is linear in $g$. For fixed $g,\widetilde g\in\mathcal G_*$, let $(\Delta_g,\Delta_{\widetilde g})$ denote the joint Gaussian limit of $(\Delta_{n,g},\Delta_{n,\widetilde g})$ under $P^n$. We assume that the covariance of these limits satisfies
\[
\operatorname{Cov}[\Delta_g,\Delta_{\widetilde g}]
=\langle g,\widetilde g\rangle_{\mathcal G_*}.
\]
The LAN property yields the following expansion for every fixed $g\in\mathcal G_*$:
\[
\log\frac{dP_{n,g}^{\star,ac}}{dP^n}
=\Delta_{n,g}-\frac12\|g\|_{\mathcal G_*}^2+o_{P^n}(1).
\]
Here $P_{n,g}^{\star,ac}$ is the absolutely continuous component of $P^\star_{n,g}$ relative to $P^n$.
Suppose also that the parameter functional is regular in the experiments $\{P^\star_{n,g}:g\in\mathcal G_*\}$ in the sense defined in Section \ref{sec:ts_fixed_bounds}, with continuous linear derivative $\dot\psi:\mathcal G_*\to\mathbb R^p$.
\begin{Definition}[Moment-compatible LAN family]\label{def:ts_mc_lan_family}
Suppose that the baseline law $P$ satisfies Assumption \ref{assumption:ts_local} and Assumption \ref{assumption:ts_identification} (i). The family $\{P^\star_{n,g}:g\in\mathcal G_*\}$ belongs to $\mathfrak M_{\mathrm{MC}}(P)$ if it satisfies conditions (a)--(d) below.
\begin{enumerate}
\item[(a)] For every fixed $g$, the equation $E_{P^\star_{n,g}}[M_{n,\theta}]=0$ has the unique local solution $\theta=\psi(P^\star_{n,g})$ for all sufficiently large $n$.
\item[(b)] For every $h\in\mathbb R^p$, the family contains a direction $g_h\in\mathcal G_*$, with $h\mapsto g_h$ linear, such that
\[
\Delta_{n,g_h}=h'\Delta_{n,\theta_0}+o_{P^n}(1),\qquad
\dot\psi(g_h)=h.
\]
\item[(c)] For every finite collection $g_1,\ldots,g_s\in\mathcal G_*$,
$(M_{n,\theta_0}/\sqrt n,\Delta_{n,g_1},\ldots,\Delta_{n,g_s})$ converges jointly under $P^n$ to a centered Gaussian vector
$(Z,\Delta_{g_1},\ldots,\Delta_{g_s})$.
\item[(d)] For every fixed $r\in\mathcal G_*$ with $\dot\psi(r)=0$, nuisance-score orthogonality holds:
\begin{equation}\label{eq:ts_mc_score_orthogonality}
\operatorname{Cov}[Z,\Delta_r]=0,
\end{equation}
where $(Z,\Delta_r)$ denotes the Gaussian limit in condition (c).

\end{enumerate}
\end{Definition}

The class includes the fixed-reference family $\{\bar P_{n,h}:h\in\mathbb R^p\}$ studied in Section \ref{sec:ts_fixed_bounds}, so the results below extend Theorems \ref{thm:ts_fixed_convolution} and \ref{thm:ts_fixed_lam}.

Condition (b) requires the family to contain the benchmark parameter-changing directions. For each $h$, it must include a direction $g_h$ with the matching central sequence and parameter derivative.
A submodel omitting the required directions may have a smaller bound. Beyond these benchmark directions, the class permits nuisance perturbations of arbitrary dimension and structure, subject to moment compatibility and the stated LAN regularity conditions.

Condition (d) is part of the definition of $\mathfrak M_{\mathrm{MC}}(P)$ because the efficiency result requires nuisance-score orthogonality. It is not, however, an arbitrary condition imposed solely to obtain that result: for directions satisfying the primitive conditions in the following assumption, condition (d) follows from the exact moment restriction in condition (a) and the regularity conditions.

\begin{Assumption}\label{assumption:ts_mc_iv_primitive}
Fix a nuisance direction $g\in\mathcal G_*$ with $\dot\psi(g)=0$, and write $\theta_n=\psi(P^\star_{n,g})$. Assume:
\begin{enumerate}
\item[(i)] The moment restriction holds exactly at $\theta_n$, that is, $E_{P^\star_{n,g}}[M_{n,\theta_n}]=0$, and $\theta_n=\theta_0+o(1/\sqrt n)$.
\item[(ii)] $P^\star_{n,g}$ is the law of the first $n$ observations of a strictly stationary process whose strong-mixing coefficients are bounded by $\alpha_g(r)$ with $\sum_{r=1}^\infty\alpha_g(r)^{\delta/(2+\delta)}<\infty$ for some $\delta >0$.

\item[(iii)] On a convex open neighborhood $U$ of $\theta_0$, $m(y,\cdot)$ is continuously differentiable for $(P^\star_{n,g})_1$-almost every $y\in\mathcal Y$, and
\[
\sup_n E_{P^\star_{n,g}}\left[\|m(Y_1,\theta_0)\|^{2+\delta}+\sup_{\theta\in U}\left\|\frac{\partial m(Y_1,\theta)}{\partial\theta'}\right\|^{2+\delta}\right]<\infty.
\]
\end{enumerate}
\end{Assumption}

Because $\dot\psi(g)=0$, parameter regularity gives $\sqrt n(\theta_n-\theta_0)\to0$. Thus, the rate condition in (i) expresses that this nuisance direction has no first-order effect on the parameter root at the $n^{-1/2}$ local scale.

\begin{Proposition}\label{prop:ts_mc_condition_iv}
Let $g\in\mathcal G_*$ satisfy $\dot\psi(g)=0$. If Assumption \ref{assumption:ts_mc_iv_primitive} holds for $g$, then the Gaussian limits in condition (c) of Definition \ref{def:ts_mc_lan_family} satisfy $\operatorname{Cov}[Z,\Delta_g]=0$.
\end{Proposition}

The proposition gives primitive conditions for verifying (d) along zero-derivative directions. The next lemma uses this orthogonality together with the benchmark directions in (b) to identify the covariance between the normalized moment vector and every LAN score.

\begin{Lemma}\label{lemma:ts_universal_moment_score}
Suppose conditions (b)--(d) in Definition \ref{def:ts_mc_lan_family} hold. Then, for every fixed $g\in\mathcal G_*$, the Gaussian limits in condition (c) satisfy
\begin{equation}\label{eq:ts_universal_moment_score}
\operatorname{Cov}[Z,\Delta_g]=-G_0\dot\psi(g).
\end{equation}
\end{Lemma}

We next show that the parameter-changing score directions are themselves orthogonal to nuisance scores. For any $h\in\mathbb R^p$, let $g_h$ denote the benchmark direction in condition (b) corresponding to $h$. Conditions (b)--(c) imply that its limiting score is
$-h'G_0'\Sigma_{\theta_0}^{-1}Z$.
The LAN information inner product and the covariance identity in Lemma \ref{lemma:ts_universal_moment_score} then give
\[
\langle g_h,r\rangle_{\mathcal G_*}
=\operatorname{Cov}[-h'G_0'\Sigma_{\theta_0}^{-1}Z,\Delta_r]
=-h'G_0'\Sigma_{\theta_0}^{-1}\operatorname{Cov}[Z,\Delta_r]
=h'I_{\theta_0}\dot\psi(r)=0.
\] Hence the parameter-score directions are orthogonal to the nuisance space $\{r:\dot\psi(r)=0\}$. 

The above results show that any $g\in\mathcal G_*$ has the orthogonal decomposition
\[
g=g_{\dot\psi(g)}+r,\qquad \dot\psi(r)=0,\qquad
\langle g_{\dot\psi(g)},r\rangle_{\mathcal G_*}=0.
\]
Since $\dot\psi_j(r)=0$ for every such $r$, the Riesz representer $v_j$ introduced in Section \ref{sec:ts_fixed_bounds} is orthogonal to all of them, and hence lies in the span of the parameter-score directions $\{g_h:h\in\mathbb R^p\}$.
Therefore, although nuisance perturbations can change the process law, they do not change the Gaussian component of the efficiency bound for the parameter.

\begin{Theorem}[Efficiency Bounds for Moment-Compatible LAN Families]\label{thm:ts_universal_lan}
For every family $\{P^\star_{n,g}:g\in\mathcal G_*\}\in\mathfrak M_{\mathrm{MC}}(P)$, the convolution and finite-set LAM conclusions of Theorems \ref{thm:ts_fixed_convolution} and \ref{thm:ts_fixed_lam} hold, where the outer supremum in the finite-set LAM conclusion ranges over nonempty finite subsets $J\subset\mathcal G_*$.
\end{Theorem}

The following corollary characterizes when an estimator attains this bound.

\begin{Corollary}\label{cor:ts_efficiency_characterization}
Under the hypotheses of Theorem \ref{thm:ts_universal_lan}, an estimator sequence $T_n$ is regular relative to the moment-compatible family $\{P^\star_{n,g}:g\in\mathcal G_*\}$ and attains the convolution bound if and only if it satisfies \eqref{eq:ts_gmm_linearity}.
Such an estimator also attains the LAM bound for bounded continuous losses covered by Theorem \ref{thm:ts_fixed_lam}.
\end{Corollary}

The corollary applies in particular to optimally weighted GMM: whenever its usual regularity conditions imply \eqref{eq:ts_gmm_linearity}, it attains the bound.

\section{Joint Parameter and Nuisance Perturbations}\label{sec:ts_joint_extension}

Section \ref{sec:ts_universal_lan} establishes the efficiency bounds for families in $\mathfrak M_{\mathrm{MC}}(P)$, but does not explain how to construct such families. This section addresses that question. Section \ref{sec:ts_joint_construction} gives a general joint parameter--nuisance LAN construction under explicit regularity conditions, in which nuisance directions form an inner-product space. Section \ref{sec:examples} verifies the construction's conditions in an overidentified Markov example with an infinite-dimensional nuisance space.

\subsection{Joint LAN Construction}\label{sec:ts_joint_construction}

We construct the joint experiment using stationary nuisance paths through $P$. Let $\mathcal B$ be an inner-product space of nuisance directions with inner product $\langle\cdot,\cdot\rangle_{\mathcal B}$. For each $b\in\mathcal B$, choose a path $t\mapsto\eta_{t,b}$ with $\eta_{0,b}=P$ such that, for every fixed $b$ and all sufficiently small $|t|$,
\[
E_{\eta_{t,b}}[m(Y_i,\theta_0)]=0,\qquad i\in\mathbb Z.
\]
Set $\eta_{t,0}=P$. For each fixed $b$, we define $\eta_{n,b}:=\eta_{1/\sqrt n,b}$. The exact moment restriction makes $\theta_0$ a root under $\eta_{n,b}$. We require this root to be locally unique for all sufficiently large $n$; hence $\psi(\eta_{n,b})=\theta_0$. This exact preservation is convenient but not essential for nuisance-score orthogonality, as shown in Section \ref{sec:ts_universal_lan}.

Let $\theta_n=\theta_0+h/\sqrt n$ for fixed $h\in\mathbb R^p$.
Write $\eta_{n,b}^k$ for the $k$-observation marginal of $\eta_{n,b}$.
For fixed $(K,h,b)$, let $Q_{k,n,h,b}^{K}$ be the law in \eqref{eq:ts_cell_law} with $P^k$ replaced by $\eta_{n,b}^k$.
After diagonalization, write $Q_{n,h,b}$ for the resulting $n$-dimensional law.
The likelihood can be decomposed as
\begin{equation}\label{eq:ts_joint_decomp}
\log\frac{dQ_{n,h,b}}{dP^n}
=\log\frac{dQ_{n,h,b}}{d\eta_{n,b}^n}
+\log\frac{d\eta_{n,b}^n}{dP^n}.
\end{equation}
The first term expands the parameter perturbation from $\theta_0$ to $\theta_n$ with the nuisance reference $\eta_{n,b}$ held fixed.
The second term expands the nuisance perturbation from $P$ to $\eta_{n,b}$, along which the parameter root remains fixed at $\theta_0$.
They generate asymptotically orthogonal parameter and nuisance central sequences.
Because the moment restrictions alone do not determine the nuisance likelihood, we directly impose the following LAN condition on the second term in \eqref{eq:ts_joint_decomp}.

\begin{Assumption}\label{assumption:ts_nuisance_lan}
For every fixed $b\in\mathcal B$, $\eta_{n,b}^n$ and $P^n$ are mutually absolutely continuous for all sufficiently large $n$, and there are measurable central sequences $\Delta_{n,\eta}(b)$, linear in $b$, such that
\begin{equation}\label{eq:ts_nuisance_lan}
\log\frac{d\eta_{n,b}^n}{dP^n}
=\Delta_{n,\eta}(b)-\frac{1}{2}\|b\|_{\mathcal B}^2+o_{P^n}(1),
\end{equation}
where
\[
(\Delta_{n,\eta}(b_1),\ldots,\Delta_{n,\eta}(b_s))
\rightsquigarrow N\!\left(0,
[\langle b_j,b_k\rangle_{\mathcal B}]_{j,k=1}^s\right)
\]
for every finite collection $b_1,\ldots,b_s\in\mathcal B$.
\end{Assumption}

The central sequence $\Delta_{n,\eta}(b)$ is the first-order random likelihood contribution in direction $b$, and $\|b\|_{\mathcal B}^2$ is its asymptotic variance and information.
Thus the inner product on $\mathcal B$ determines the limiting covariances among nuisance score directions.
Linearity and finite-dimensional Gaussian convergence specify a common Gaussian score process over these directions.
Appendix \ref{appendix:nuisance_lan} gives sufficient conditions for Assumption \ref{assumption:ts_nuisance_lan}.

To extend the blockwise parameter perturbation in \eqref{eq:ts_cell_law} to joint parameter--nuisance alternatives, we impose a uniform mixing and moment condition along each nuisance path. 

\begin{Assumption}\label{assumption:ts_cell_nuisance}
For every fixed $b \in \mathcal{B}$, the following hold.
\begin{enumerate}
\renewcommand{\labelenumi}{(\roman{enumi})}
\item $\eta_{n,b}$ is strictly stationary and $E_{\eta_{n,b}}[m(Y_1,\theta_0)]=0$. For some $\delta_b,\varepsilon_b>0$, there is a nonincreasing sequence $\bar\alpha_b(r)$ such that, for every $n$ and $r$,
\[
\alpha_{\eta_{n,b}}(r)\le\bar\alpha_b(r),\qquad
\sum_{r=1}^\infty\bar\alpha_b(r)^{\delta_b/(2+\delta_b)}<\infty,\qquad
\sup_nE_{\eta_{n,b}}\left[\|m(Y_1,\theta_0)\|^{2+\delta_b+\varepsilon_b}\right]<\infty.
\]
\item The second moments of the normalized baseline moment sums converge along the nuisance path:
\[
E_{\eta_{n,b}} \left[\frac{M_{n,\theta_0}M_{n,\theta_0}'}{n} \right]\to\Sigma_{\theta_0}.
\]
\item For some fixed neighborhood $U$ of $\theta_0$, all sufficiently large $n$, and every $\theta\in U$, $
E_{\eta_{n,b}}[\|m(Y_1,\theta)\|]<\infty$.
\end{enumerate}
\end{Assumption}

\begin{Lemma}\label{lemma:ts_orthogonality}
Suppose that Assumptions \ref{assumption:ts_local} (ii), \ref{assumption:ts_nuisance_lan}, and \ref{assumption:ts_cell_nuisance} hold.
Then, for any fixed finite collection $b_1,\ldots,b_s\in\mathcal B$, there exist jointly Gaussian, mean-zero variables $Z\in\mathbb R^l$ and $U_1,\ldots,U_s\in\mathbb R$ such that
\[
\left(\frac{M_{n,\theta_0}}{\sqrt{n}},\Delta_{n,\eta}(b_1),\ldots,\Delta_{n,\eta}(b_s)\right)
\rightsquigarrow
\left(Z, U_1,\ldots,U_s\right)
\]
under $P^n$.
Moreover, $Z$ is independent of $(U_1,\ldots,U_s)$, with
\[
\operatorname{Var}[Z]=\Sigma_{\theta_0},\qquad
\operatorname{Cov}[U_j,U_k]=\langle b_j,b_k\rangle_{\mathcal B}.
\]
\end{Lemma}

This orthogonality is the key input for the joint LAN expansion in the following lemma.

\begin{Lemma}\label{lemma:ts_short_joint_lan}
Suppose that Assumptions \ref{assumption:ts_local}, \ref{assumption:ts_nuisance_lan}, and \ref{assumption:ts_cell_nuisance} hold. Then, for every fixed $(h,b)$ with $h\ne0$, there is a cutoff sequence such that the resulting sequence $\{Q_{n,h,b}\}$ satisfies
\begin{equation}\label{eq:ts_short_joint_lan}
\log\frac{dQ_{n,h,b}}{dP^n}
=h'\Delta_{n,\theta_0}+\Delta_{n,\eta}(b)
-\frac{1}{2}h'I_{\theta_0}h-\frac{1}{2}\|b\|_{\mathcal B}^2+o_{P^n}(1).
\end{equation}

\end{Lemma}

Lemma \ref{lemma:ts_short_joint_lan} gives the joint LAN expansion for the short-block laws $Q_{n,h,b}$, but these laws need not be marginals of stationary processes. Thus, this expansion alone does not yet yield a LAN experiment within the stationary model. We next use a regenerative embedding to transfer it to stationary alternatives.

Let $g=(h,b)\in\mathcal G:=\mathbb R^p\oplus\mathcal B$, and equip $\mathcal G$ with the inner product
\[
\langle(h,b),(\widetilde h,\widetilde b)\rangle_{\mathcal G}
=h'I_{\theta_0}\widetilde h+\langle b,\widetilde b\rangle_{\mathcal B}.
\]
Write $\Delta_{n,g}=h'\Delta_{n,\theta_0}+\Delta_{n,\eta}(b)$ and
$\|g\|_{\mathcal{G}}^2=h'I_{\theta_0}h+\|b\|_{\mathcal B}^2$.
For $h\ne0$, embed $Q_{n,h,b}$ using \eqref{eq:ts_regenerative_process} to obtain $R_{n,h,b}$, and set $P_{n,g}=R_{n,h,b}^n$. For $h=0$, set $R_{n,0,b}=\eta_{n,b}$ and $P_{n,(0,b)}=\eta_{n,b}^n$.
The following proposition shows that this embedding preserves the LAN expansion for the absolutely continuous component of the stationary experiment.

\begin{Proposition}\label{prop:ts_stationary_lan}
Suppose that Assumptions \ref{assumption:ts_local}, \ref{assumption:ts_nuisance_lan}, and \ref{assumption:ts_cell_nuisance} hold.
Then, for each fixed $g=(h,b)$ with $h\ne0$, we can choose the regenerative embedding so that the absolutely continuous component of $P_{n,g}$ has the LAN expansion:
\begin{equation}\label{eq:ts_joint_lan}
\log\frac{dP_{n,g}^{ac}}{dP^n}
=\Delta_{n,g}-\frac{1}{2}\|g\|_{\mathcal{G}}^2+o_{P^n}(1).
\end{equation}
\end{Proposition}

For $h=0$, the LAN expansion and mutual contiguity follow directly from Assumption \ref{assumption:ts_nuisance_lan}.
For $h\ne0$, the singular part of $P_{n,g}$ has mass at most $(n-1)/(q_n(h,b)+1/2)\to0$, since singularity arises only at regenerative joins. Together with \eqref{eq:ts_joint_lan}, whose limiting likelihood ratio is positive with mean one, this yields mutual contiguity.

We now verify conditions (a)--(d) of Definition \ref{def:ts_mc_lan_family} for this family, under the hypotheses of Proposition \ref{prop:ts_stationary_lan} and the identification condition in Section \ref{sec:ts_bounds}.
Exact moment restrictions and identification give $\psi(P_{n,g})=\theta_0+h/\sqrt{n}$,
which verifies condition (a) and implies that the directional derivative
$\dot\psi(g):=\lim_{n\to\infty}\sqrt n(\psi(P_{n,g})-\theta_0)$ equals $h$ for $g=(h,b)$.
The directions $g_h=(h,0)$ satisfy $\Delta_{n,g_h}=h'\Delta_{n,\theta_0}$ and $\dot\psi(g_h)=h$, so condition (b) holds.
The joint LAN expansions and Lemma \ref{lemma:ts_orthogonality} give the joint Gaussian convergence in condition (c).
Since $\dot\psi(h,b)=h$, the zero-derivative directions are exactly those of the form $(0,b)$.
For these directions, Lemma \ref{lemma:ts_orthogonality} gives $\operatorname{Cov}[Z,\Delta_{(0,b)}]=0$, which verifies condition (d).
Hence the constructed family belongs to $\mathfrak M_{\mathrm{MC}}(P)$.
Corollary \ref{cor:ts_efficiency_characterization} therefore extends regularity and attainment to the joint family: every estimator satisfying \eqref{eq:ts_gmm_linearity} is regular and efficient along all the constructed simultaneous perturbations, with the same efficiency-bound covariance $I_{\theta_0}^{-1}$.
In particular, the optimally weighted GMM estimator satisfies this conclusion whenever \eqref{eq:ts_gmm_linearity} holds.

\subsection{Markov Example}\label{sec:examples}

This subsection illustrates the joint construction in a Markov model with three features: the baseline is genuinely dependent, the moments are overidentified, and the nuisance space perturbs the serial dependence in infinitely many directions. The nuisance path satisfies Assumptions \ref{assumption:ts_nuisance_lan} and \ref{assumption:ts_cell_nuisance}, and the baseline satisfies Assumption \ref{assumption:ts_local}, so the general construction of Section \ref{sec:ts_joint_construction} applies. In this model, however, the joint alternatives can also be taken to be stationary Markov laws obtained by an exponential Doob transform of the perturbed kernel, which is more natural than a regenerative embedding and gives a likelihood that is an explicit product of transition densities. We show that this construction also belongs to $\mathfrak M_{\mathrm{MC}}(P)$, with an explicit likelihood expansion.

Let $\pi_{\theta_0}$ be uniform on $[\theta_0-1,\theta_0+1]$ and fix $0<|\rho|<1$. Let $P$ be the stationary Markov law with transition kernel
\[
K_0(x,dy)=\{1+\rho(x-\theta_0)(y-\theta_0)\}\pi_{\theta_0}(dy).
\]
Its invariant distribution is $\pi_{\theta_0}$, and $E_P[Y_{i+1}\mid Y_i]=\theta_0+(\rho/3)(Y_i-\theta_0)$, so the baseline is genuinely dependent. Consider the overidentified moments
\[
m(y,\theta)=\bigl(y-\theta,(y-\theta)^3\bigr)'.
\]
The long-run covariance and moment derivative are
\[
\Sigma_{\theta_0}
=\begin{pmatrix}1/3&1/5\\1/5&1/7\end{pmatrix}
+\frac{2\rho}{1-\rho/3}
\begin{pmatrix}1/9&1/15\\1/15&1/25\end{pmatrix},
\qquad G_0=(-1,-1)'.
\]
The optimal-GMM variance using both moments, $I_{\theta_0}^{-1}=(G_0'\Sigma_{\theta_0}^{-1}G_0)^{-1}$, is strictly below the first-moment-only variance $\Sigma_{11}=1/3+2\rho/[9(1-\rho/3)]$. Strictness follows because $G_{0,2}/G_{0,1}=1$ while $\Sigma_{21}/\Sigma_{11}=3/5$.

We construct a nuisance path $\eta_{t,b}$ that changes serial dependence while keeping the marginal distribution $\pi_{\theta_0}$ fixed. Let $\mathcal B$ be the space of bounded measurable functions satisfying, for $\pi_{\theta_0}$-almost every $x$ and $y$,
\begin{equation}\label{eq:ts_b_centering1}
\int b(x,y)\,\pi_{\theta_0}(dy)=0,
\end{equation}
\begin{equation}\label{eq:ts_b_centering2}
\int b(x,y)\,\pi_{\theta_0}(dx)=0.
\end{equation}
For each fixed $b\in\mathcal B$, define
\[
K_{t,b}(x,dy)=\{1+\rho(x-\theta_0)(y-\theta_0)+tb(x,y)\}\pi_{\theta_0}(dy),
\qquad |t|\|b\|_\infty<\frac{1-|\rho|}{2}.
\]
The first centering condition in \eqref{eq:ts_b_centering1} makes this a transition kernel, and the second in \eqref{eq:ts_b_centering2} preserves $\pi_{\theta_0}$. Since $|x-\theta_0|,|y-\theta_0|\le1$ and $|t|\|b\|_\infty<(1-|\rho|)/2$, the transition density is bounded below by $(1-|\rho|)/2$. Equivalently, for every measurable set $A$, $K_{t,b}(x,A)\ge[(1-|\rho|)/2]\pi_{\theta_0}(A)$, uniformly over admissible $t$ and fixed $b$. This common Doeblin minorization gives geometric mixing along each fixed path; see, e.g., \citet{meyn1993markov}. Relative to $K_0$, the one-transition likelihood ratio is
\[
1+t s_b(x,y),\qquad s_b(x,y)=\frac{b(x,y)}{1+\rho(x-\theta_0)(y-\theta_0)}.
\]
For $b,\widetilde b\in\mathcal B$, define
\[
\langle b,\widetilde b\rangle_{\mathcal B}
=E_P[s_b(Y_{i-1},Y_i)s_{\widetilde b}(Y_{i-1},Y_i)]
=\int\frac{b(x,y)\widetilde b(x,y)}{1+\rho(x-\theta_0)(y-\theta_0)}\,\pi_{\theta_0}(dx)\pi_{\theta_0}(dy).
\]
The centering conditions make these transition scores martingale differences. Setting $t=1/\sqrt n$ gives the nuisance likelihood expansion
\[
\log\frac{d\eta_{n,b}^n}{dP^n}
=\Delta_{n,\eta}(b)-\frac{1}{2}\|b\|_{\mathcal B}^2+o_{P^n}(1),
\qquad
\Delta_{n,\eta}(b)=\frac1{\sqrt n}\sum_{i=2}^n s_b(Y_{i-1},Y_i).
\]

We now construct joint alternatives in this model and verify that they form a family in $\mathfrak M_{\mathrm{MC}}(P)$. For a direction $(h,b)$, we first perturb the transition kernel along $b$ at $t=1/\sqrt n$, and then apply an exponential Doob transform whose multiplier is chosen so that the resulting stationary Markov law $\widetilde P_{n,h,b}$ satisfies the moment restrictions exactly at $\theta_n=\theta_0+h/\sqrt n$. At first order, the kernel perturbation contributes $\Delta_{n,\eta}(b)$ and the moment correction contributes $h'\Delta_{n,\theta_0}$, so that
\[
\log\frac{d\widetilde P_{n,h,b}^n}{dP^n}
=h'\Delta_{n,\theta_0}+\Delta_{n,\eta}(b)
-\frac{1}{2}h'I_{\theta_0}h-\frac{1}{2}\|b\|_{\mathcal B}^2+o_{P^n}(1).
\]
This expansion, together with the exact moment restrictions at $\theta_n$, gives conditions (a)--(c) of Definition \ref{def:ts_mc_lan_family}, with $\dot\psi(h,b)=h$. For the zero-derivative directions $(0,b)$, the law is the nuisance path itself, which preserves the moment restrictions exactly at $\theta_0$; the common Doeblin bound and the bounded smooth moments verify the conditions of Assumption \ref{assumption:ts_mc_iv_primitive}, and hence condition (d). Appendix \ref{appendix:example_details} gives the details. Therefore, for every fixed $(h,b)$, estimators with the efficient asymptotic linear representation attain the bound $I_{\theta_0}^{-1}$, and optimally weighted GMM does so whenever its usual regularity conditions yield that representation.

\section{Conclusion}\label{sec:conclusion}
This paper addresses whether the efficiency bound under unconditional moment restrictions extends beyond the GMM class. We construct stationary local alternatives that yield convolution lower bounds for regular estimators and finite-set LAM lower bounds for arbitrary estimator sequences, with the covariance of the optimally weighted GMM estimator as their Gaussian benchmark. Sharpness extends to maintained moment-compatible LAN families, which may also allow local perturbations of the nuisance process law. Under the efficient asymptotic linear representation, optimally weighted GMM attains these bounds whenever its usual regularity conditions imply that representation.

The lower bounds apply to any broader local model containing the constructed alternatives, whereas sharpness is established only within the maintained moment-compatible LAN families. Establishing sharpness over the full stationary model would require characterizing its entire tangent set, that is, all regular local perturbations that are compatible with stationarity and the moment restrictions. Without a specified transition model, we are not aware of a tractable way to do so, and it appears out of reach at present. Sharpness over the full model therefore remains an open question.

\bibliographystyle{chicago}
\bibliography{efficiency}

\clearpage
\appendix

\section{Block Projection and Stationarization}

\paragraph{Proof of Proposition \ref{prop:ts_kl_projection}.}
Since $\lambda_F^k(\theta)$ lies in the interior of the domain of finiteness, $E_{F^k}[\exp(\lambda'M_{k,\theta})]$ is finite on a neighborhood of this point.
The resulting local exponential bounds justify differentiation under the integral by dominated convergence.
Thus the first-order condition at the interior minimizer gives
\[
E_{F^k}[M_{k,\theta}\exp(\lambda_F^k(\theta)'M_{k,\theta})]=0.
\]
Let $Q^*$ be the probability law defined by the right-hand side of \eqref{kl_model}.
The first-order condition and individual moment integrability give $Q^*\in\mathcal Q_\theta^k$.
Writing $Z_F=E_{F^k}[\exp(\lambda_F^k(\theta)'M_{k,\theta})]$, we have $0<Z_F\le1$ and
\[
\int\log\left(\frac{dQ^*}{dF^k}\right)dQ^*=-\log Z_F<\infty.
\]
For every $Q\in\mathcal Q_\theta^k$ with $Q\ll F^k$, the moment restriction and the definition of $Q^*$ give
\[
\int\log\left(\frac{dQ}{dF^k}\right)dQ
=\int\log\left(\frac{dQ}{dQ^*}\right)dQ-\log Z_F
\ge-\log Z_F.
\]
The inequality follows from nonnegativity of the KL divergence, with equality if and only if $Q=Q^*$. Thus $Q^*$ is the unique minimizer, establishing existence and uniqueness. \hfill$\square$

\paragraph{Proof of Lemma \ref{lemma:ts_stationarization}.}
Fix $q$ and $\theta$. For $k=q,q+1$, the cycle laws $Q^k$ have integrable individual moments and satisfy $E_{Q^k}[M_{k,\theta}]=0$ by hypothesis.
Let $\mathsf{P}^0$ be the law obtained by taking the boundary between coordinates 0 and 1 as the initial block boundary and concatenating independent blocks in both directions. For each block, choose its length $k\in\{q,q+1\}$ with probability $1/2$, then draw the block from $Q^k$. Let $L_0$ be the length of the first block starting at coordinate $1$, and define the shift $S$ by $(Sy)_i=y_{i+1}$. Then $E_{\mathsf{P}^0}[L_0]=q+1/2$.

By the discrete-time version of Theorem 6(b) in \citet{thorisson1992construction}, the construction in Section \ref{sec:ts_construction} yields a strictly stationary law $R_{q,\theta}$ with consistent finite-dimensional marginals. Also, it follows from Theorem 6(e) that, for any measurable scalar function $f$ satisfying
\begin{equation}\label{eq:ts_regenerative_reward_integrability}
E_{\mathsf{P}^0}\left[\sum_{j=0}^{L_0-1}|f(S^jY)|\right]<\infty,
\end{equation}
we have
\[
E_{R_{q,\theta}}[f(Y)]
=\frac{1}{E_{\mathsf{P}^0}[L_0]}E_{\mathsf{P}^0}\left[\sum_{j=0}^{L_0-1}f(S^jY)\right].
\]
The assumed individual-moment integrability under $Q^q$ and $Q^{q+1}$ implies condition \eqref{eq:ts_regenerative_reward_integrability} for each coordinate $f_r(Y)=m_r(Y_1,\theta)$, $r=1,\ldots,l$. Applying the scalar identity coordinatewise gives
\[
E_{R_{q,\theta}}[m(Y_1,\theta)]
=\frac{E_{Q^q}[M_{q,\theta}]+E_{Q^{q+1}}[M_{q+1,\theta}]}{2q+1}=0.
\]
Stationarity gives the same equality at every time.

It remains to establish the geometric strong-mixing claim. We do so by tracking the residual block length. For each $t$, let $L_t$ be the length of the block containing $Y_t$, and let $J_t$ be the position of $Y_t$ within that block. Define the residual length
\[
D_t=L_t-J_t+1,
\]
the number of observations from $Y_t$ through the end of its block, including $Y_t$. Thus $D_t$ decreases by one within a block; when it reaches $1$, the next block begins and $D_{t+1}$ is $q$ or $q+1$ with probability $1/2$ each. Its transition kernel $K$ is
\[
K(d,d-1)=1,\quad 2\le d\le q+1,\qquad
K(1,q)=K(1,q+1)=\frac12.
\]
The return times to state $1$ include $q$ and $q+1$, so $K$ is irreducible and aperiodic. By the finite-state Markov-chain coupling theorem, a $K$-chain $(D_t^{(d)})$ started at $d$ can be coupled coalescently with the residual-length chain $(\widetilde D_t)$ of a stationary copy $\widetilde Y\sim R_{q,\theta}$ of the full regenerative process, so that the meeting time $\tau=\inf\{t\ge0:D_t^{(d)}=\widetilde D_t\}$ satisfies
\[
\sup_{d\in\{1,\ldots,q+1\}}\Pr\nolimits^{(d)}(\tau>t)\le C_q\rho_q^t,\qquad t\ge0,
\]
for some $C_q<\infty$ and $0<\rho_q<1$. Here $\Pr\nolimits^{(d)}$ denotes the coupling law with initial state $D_0^{(d)}=d$.

By stationarity, consider the split after time $0$. Conditional on $\mathcal F_0^Y=\sigma(Y_i:i\le0)$, the residual state and the remainder of the current block may depend on the past. The residual-chain coupling has a meeting-time tail bound uniform over the residual state. Once the chains meet, their residual times agree, so a common block boundary occurs within at most $q+1$ steps. The possibly past-dependent remainders of the current blocks are over by then. From that common boundary onward, fresh blocks are independent of the past; couple their lengths and observations identically. Thus the future sequences agree from time $\tau+q+1$. Write $\mathcal L_{R_{q,\theta}}((Y_j)_{j\ge r})$ for the law of the future sequence under $R_{q,\theta}$, and $\mathcal L_{R_{q,\theta}}((Y_j)_{j\ge r}\mid\mathcal F_0^Y)$ for its regular conditional law given the past. The coupling inequality bounds the expected total-variation distance between the conditional future law and its stationary marginal law; the definition of $\alpha$ then yields
\[
\begin{aligned}
\alpha_{R_{q,\theta}}(r)
&\le E_{R_{q,\theta}}\left[\left\|\mathcal L_{R_{q,\theta}}((Y_j)_{j\ge r}\mid\mathcal F_0^Y)
-\mathcal L_{R_{q,\theta}}((Y_j)_{j\ge r})\right\|_{\mathrm{TV}}\right]\\
&\le \sup_{d\in\{1,\ldots,q+1\}}\Pr\nolimits^{(d)}(\tau+q+1>r)\\
&\le C'_q\rho_q^r.
\end{aligned}
\]
Hence $R_{q,\theta}$ is geometrically strongly mixing, with constants depending on $q$ but not on the cycle laws.
\hfill$\square$

\paragraph{Proof of Theorem \ref{thm:stationarization_transfer}.}

Since $q_n/n \to \infty$, we have $q_n \ge n$ for all sufficiently large $n$.
Work on the probability space carrying the regenerative construction, and let $N_n$ denote the event that the observation window $Y_1, \dots, Y_n$ contains no block join. Since ordinary blocks have lengths $q_n$ and $q_n +1$ with equal probability, their mean length is $\bar L_n = q_n +1/2$. Under equilibrium initialization, the block containing $Y_1$ has length $k$ with probability $k/(2\bar{L}_n)$ for
$k \in \{q_n, q_n +1\}$, and the position of $Y_1$ within that block is uniform conditional on its length.
Thus, by stationarity, for each $i=1, \dots, n-1$,

\[
\Pr(\text{join between }Y_i\text{ and }Y_{i+1})
=\sum_{k\in\{q_n,q_n+1\}}\frac{k}{2\bar L_n}\frac1k
=\frac1{\bar L_n}.
\]
Since every cycle has length at least $q_n\ge n$, at most one of these gaps can be a join, and hence
\begin{equation}\label{eq:ts_join_probability}
\Pr(N_n^c)=\sum_{i=1}^{n-1}\Pr(\text{join between }Y_i\text{ and }Y_{i+1})
=\frac{n-1}{q_n+1/2}.
\end{equation}

Let $B_n$ denote the conditional observation law given $N_n$.
Conditional further on the length $k$ of the containing block and the position $j$ of time $1$ within it, the observation window has law $(Q_n^k)^{j:j+n-1}$.
Before conditioning on $N_n$, every admissible pair $(k,j)$ has the same probability $1/(2q_n+1)$.
Hence, conditional on $N_n$, $B_n$ is the equally weighted mixture over the $2q_n-2n+3$ admissible pairs, and convexity of total variation gives
\[
\|B_n-Q_n^n\|_{\mathrm{TV}}\le\delta_n,
\]
where $\delta_n$ is defined by \eqref{eq:ts_stationarization_interior_stability}.
Conditioning on $N_n$ and its complement, and using that the total-variation distance between any two probability laws is at most one, gives
\[
\|R_n^n-Q_n^n\|_{\mathrm{TV}}
\le\delta_n+\Pr(N_n^c)
=\delta_n+\frac{n-1}{q_n+1/2},
\]
which establishes the total-variation bound.

To establish the theorem’s likelihood-ratio comparison, write $R_n^n=R_n^{n,ac}+ R_n^{n,s}$ for its Lebesgue decomposition relative to $P^n$. Since $Q_n^n\ll P^n$, for every measurable set $A$,
\[
 (R_n^n-Q_n^n)(A)
=\int_A\left(\frac{dR_n^{n,ac}}{dP^n}-\frac{dQ_n^n}{dP^n}\right)dP^n
+R_n^{n,s}(A).
\]
The two terms on the right-hand side are mutually singular, so the definition of total variation gives
\[
2\|R_n^n-Q_n^n\|_{\mathrm{TV}}
=\left\|\frac{dR_n^{n,ac}}{dP^n}-\frac{dQ_n^n}{dP^n}\right\|_{L_1(P^n)}
+R_n^{n,s}(\mathcal Y^n).
\]
By this total-variation bound,
\[
\left\|\frac{dR_n^{n,ac}}{dP^n}-\frac{dQ_n^n}{dP^n}\right\|_{L_1(P^n)}
+R_n^{n,s}(\mathcal{Y}^n)\to0.
\]
Let $L_n=dQ_n^n/dP^n$ and $A_n=dR_n^{n,ac}/dP^n$. The $L_1(P^n)$ convergence above gives $A_n-L_n=o_{P^n}(1)$. Mutual contiguity implies $P^n(L_n=0)\to0$ and $L_n^{-1}=O_{P^n}(1)$ on $\{L_n>0\}$. Hence, on this event,
\[
\frac{A_n}{L_n}-1=\frac{A_n-L_n}{L_n}=o_{P^n}(1),
\]
and continuity of the logarithm at $1$ gives
\[
\log\left(\frac{dR_n^{n,ac}/dP^n}{dQ_n^n/dP^n}\right)=o_{P^n}(1).
\]
The total-variation convergence also transfers mutual contiguity. For any event sequence $E_n$, $|R_n^n(E_n)-Q_n^n(E_n)|\le\|R_n^n-Q_n^n\|_{\mathrm{TV}}\to0$. Thus $P^n(E_n)\to0$ implies $R_n^n(E_n)\to0$ via contiguity of $Q_n^n$ to $P^n$, and $R_n^n(E_n)\to0$ implies $P^n(E_n)\to0$ via the reverse contiguity.
\hfill$\square$

\section{Proofs of the Fixed-Reference LAN Results}\label{appendix:ts_fixed_reference}

The goal of this section is to prove Theorem \ref{thm:ts_fixed_reference}. We first establish joint Gaussian limits for moment sums over disjoint intervals (Lemma \ref{cell:lem:partition}) and existence, uniqueness, and limits of the KL projections (Lemma \ref{cell:lem:root}); these yield the short-block LAN expansion in Lemma \ref{lemma:ts_short_lan}. To compare long-block and short-block projections, we first replace each cell sum at $\theta_n$ by its baseline sum plus the local drift, and its finite-sample multiplier by $u_h$ (Lemma \ref{cell:lem:cellsubstitution}). We then show that, in the relevant kernel expectations, the exterior interval sums can be asymptotically decoupled from the window and replaced by independent Gaussian limits (Lemma \ref{cell:lem:decouple}). These steps yield the uniform total-variation bound for all length-$n$ window marginals in Lemma \ref{cell:lem:interior}. Finally, a diagonal argument lets the cutoff and number of cells increase while the average discrepancy vanishes, verifying the interior-stability condition in Theorem \ref{thm:stationarization_transfer} and proving the result.

Under Assumption \ref{assumption:ts_local}, there is a finite constant $C$ such that, for every finite interval $J$,
\begin{equation}\label{cell:eq:varbound}
E_P[\|M_{J,\theta_0}\|^2] \le C|J|,
\end{equation}
where $|J|$ denotes its cardinality. Indeed, by stationarity, the left-hand side divided by $|J|$ equals $E_P\|M_{|J|,\theta_0}\|^2/|J|$, which is bounded for all sufficiently large $|J|$ by Assumption \ref{assumption:ts_local} (ii). Also, for each of the finitely many smaller values of $|J|$, finiteness follows from Assumption \ref{assumption:ts_local} (iv).

Let $\mathcal F\subseteq\sigma(Y_j:j\le s)$ and $\mathcal G\subseteq\sigma(Y_j:j\ge s+d)$ for some $s,d$, and let $F$ and $G$ be bounded real-valued random variables measurable with respect to $\mathcal F$ and $\mathcal G$, respectively. Then it follows that
\[
E_P\left[\left|E_P[G\mid\mathcal F]-E_P[G]\right|\right]
\le4\alpha_P(d)\|G\|_\infty,
\]
where $\|\cdot\|_\infty$ denotes the supremum norm.
See, e.g., \citet[Theorem~14.2]{davidson1994stochastic}.
Since $F$ is $\mathcal F$-measurable,
\[
E_P[FG]-E_P[F]E_P[G]=E_P\left[F\{E_P[G\mid\mathcal F]-E_P[G]\}\right],
\]
so the same bound gives
\begin{equation}\label{cell:eq:mixing}
|E_P[FG]-E_P[F]E_P[G]|\le4\alpha_P(d)\|F\|_\infty\|G\|_\infty.
\end{equation}

\begin{Lemma}\label{cell:lem:partition}
Suppose that Assumption \ref{assumption:ts_local} holds. For fixed $s$, let $J_{1,n},\ldots,J_{s,n}$ be disjoint intervals satisfying $|J_{v,n}|/n\to t_v\ge0$ for $v=1,\ldots,s$. Then we have
\begin{equation}\label{cell:eq:partition_limit}
\left(\frac{M_{J_{v,n},\theta_0}}{\sqrt n}\right)_v\ \rightsquigarrow\ (V_v)_v.
\end{equation}
Here, $V_1,\ldots,V_s$ are mutually independent and $V_v\sim N(0,t_v\Sigma_{\theta_0})$ for each $v=1,\ldots,s$.
\end{Lemma}
\paragraph{Proof of Lemma \ref{cell:lem:partition}.}
For intervals with $t_v=0$, the normalized sums converge to zero in $L_2(P)$ by \eqref{cell:eq:varbound}. For each interval with $t_v>0$, we trim $d_n=\lfloor\sqrt n\rfloor$ observations from each endpoint. Then, the resulting change in its normalized sum converges to zero in $L_2(P)$. By stationarity and Assumption \ref{assumption:ts_local} (ii), each retained interval has the Gaussian marginal limit in \eqref{cell:eq:partition_limit}. Since the retained intervals are separated by $d_n\to\infty$, the mixing bound \eqref{cell:eq:mixing}, applied to their bounded characteristic functions, shows that their joint characteristic function asymptotically factors. Their limits are therefore independent. Reintroducing the negligible trimmed sums proves the claimed joint convergence.
\hfill$\square$\par

\medskip

Fix an integer $a\ge2$ and a cutoff $K>0$.
For $k=an$, partition $\{1,\ldots,k\}$ into $a$ cells of length $n$.
For $k=an+1$, use $a-1$ cells of length $n$ and one final cell of length $n+1$.
For $k=n$ use a single cell.
Let these cells be $W_v$, $v=1,\ldots,a_k$, where $a_k$ is the number of cells, and define
\[
T_{v,n,h}=\frac{M_{W_v,\theta_n}}{\sqrt n},\qquad
T_{n,h}=\sum_{v=1}^{a_k}T_{v,n,h},\qquad
A_{k,n,h}^{K}=\bigcap_{v=1}^{a_k}\{\|T_{v,n,h}\|\le K\}.
\]
We define
\begin{equation}\label{cell:eq:D}
D_{k,n,h}^{K}(u)=E_{P^k}\left[e^{u'T_{n,h}}\mathbf 1_{A_{k,n,h}^{K}}\right].
\end{equation}
Because $A_{k,n,h}^{K}$ does not depend on $u$ and $\|T_{n,h}\|\le a_kK$ on $A_{k,n,h}^{K}$, differentiation under the expectation is justified and gives
\begin{equation}\label{cell:eq:derivatives}
\frac{\partial}{\partial u}\log D_{k,n,h}^{K}(u)=E_{Q_u^k}[T_{n,h}],\qquad
\frac{\partial^2\log D_{k,n,h}^{K}(u)}{\partial u\,\partial u'}=\operatorname{Var}_{Q_u^k}[T_{n,h}],
\end{equation}
where $dQ_u^k/dP^k=e^{u'T_{n,h}}\mathbf1_{A_{k,n,h}^{K}}/D_{k,n,h}^{K}(u)$.
These identities hold for every $u\in\mathbb R^l$ whenever $P^k(A_{k,n,h}^{K})>0$.

Let $V\sim N(0,\Sigma_{\theta_0})$ and put
\[
p_K=\Pr(\|V\|\le K),\qquad
\Sigma_K=\operatorname{Var}[V\mid\|V\|\le K].
\]
For each fixed $h$, define
\[
\mu_h=G_0h,\qquad
u_h=-\Sigma_{\theta_0}^{-1}\mu_h,\qquad
c_h=\mu_h'\Sigma_{\theta_0}^{-1}\mu_h.
\]
For $X\sim N(\mu_h,\Sigma_{\theta_0})$, the exponential tilting factor is
\[
\frac{e^{u_h'x}}{E[e^{u_h'X}]}=e^{u_h'x+c_h/2}.
\]
Multiplying the $N(\mu_h,\Sigma_{\theta_0})$ density by this factor gives the $N(0,\Sigma_{\theta_0})$ density.

\begin{Lemma}\label{cell:lem:root}
For fixed $a,K,h$, and all sufficiently large $n$, each transform \eqref{cell:eq:D} with $k\in\{n,an,an+1\}$ has a unique finite minimizer $u_{k,n,h}^{K}$. Let $a_k=1$ for $k=n$ and $a_k=a$ for $k\in\{an,an+1\}$.
We then obtain
\begin{align}
u_{k,n,h}^{K}&\to u_h,\label{cell:eq:rootlimit}\\
D_{k,n,h}^{K}(u_{k,n,h}^{K})
&\to (e^{-c_h/2}p_K)^{a_k}.\label{cell:eq:Dlimit}
\end{align}
The projected law
\begin{equation}\label{cell:eq:Q}
\frac{dQ_{k,n,h}^{K}}{dP^k}
=\frac{e^{{u_{k,n,h}^{K}}'T_{n,h}}\mathbf 1_{A_{k,n,h}^{K}}}
{D_{k,n,h}^{K}(u_{k,n,h}^{K})}
\end{equation}
satisfies $E_{Q_{k,n,h}^{K}}[M_{k,\theta_n}]=0$ exactly, and all its individual moments are integrable.
Moreover, it is the unique KL projection of $P^k(\cdot\mid A_{k,n,h}^{K})$ onto the zero-total-moment restriction.
\end{Lemma}

When $k=n$, there is a single cell, so $A_{n,n,h}^{K}=A_{n,h}^{K}$ and
$Q_{n,n,h}^{K}=Q_{n,h}^{K}$, where the right-hand sides are defined in
Section \ref{sec:ts_fixed_experiment}. We use both notations interchangeably.

\paragraph{Proof of Lemma \ref{cell:lem:root}.}
By Assumption \ref{assumption:ts_local} (iii) and stationarity, for each $v$ such that $|W_v|=n$,
\[
T_{v,n,h}=\frac{M_{W_v,\theta_0}}{\sqrt n}+\mu_h+o_P(1).
\]
For $k=an+1$, the remaining cell $W_a$ has $|W_a|=n+1$.
Apply Assumption \ref{assumption:ts_local} (iii) to the first $n$ observations in $W_a$. Assumption \ref{assumption:ts_local} (iv) and integrability of $m(Y_1,\theta_0)$ give, for the final observation,
\[
\frac{m(Y_{an+1},\theta_n)-m(Y_{an+1},\theta_0)}{\sqrt n}=o_P(1)
\]
by Markov's inequality and stationarity.
Thus, the same expansion holds for $W_a$.
Because the number of cells is fixed, these $o_P(1)$ terms vanish jointly.
Lemma \ref{cell:lem:partition} gives joint convergence to mutually independent Gaussian limits, with $T_{v,n,h}\rightsquigarrow N(\mu_h,\Sigma_{\theta_0})$ for each $v$.

Define the limiting normalizer
\[
D_{\infty,k,h}^{K}(u)
=\left(E\left[e^{u'X}\mathbf 1_{\{\|X\|\le K\}}\right]\right)^{a_k},
\]
where $X\sim N(\mu_h,\Sigma_{\theta_0})$.
For fixed $u$, view the integrands defining $D_{k,n,h}^{K}(u)$ and its first two derivatives as functions of the cell-sum vector $x=(x_1,\ldots,x_{a_k})$. On compact $u$-sets, they are bounded on the cutoff set $\{x:\max_v\|x_v\|\le K\}$, and their discontinuity set is contained in

\[
\mathcal B_K=\bigcup_{v=1}^{a_k}\left\{(x_1,\ldots,x_{a_k})\in(\mathbb R^l)^{a_k}:\|x_v\|=K\right\}.
\]
The joint Gaussian limit assigns probability zero to $\mathcal B_K$, so Portmanteau gives pointwise convergence of $D_{k,n,h}^{K}$ and its first two derivatives. On compact $u$-sets, the third derivatives of $D_{k,n,h}^{K}$ are uniformly bounded in $n$; hence $D_{k,n,h}^{K}$ and its first two derivatives are equicontinuous, and the convergence is locally uniform. Since $D_{\infty,k,h}^{K}$ is positive and bounded away from zero on compact sets, the first two derivatives of $\log D_{k,n,h}^{K}$ also converge locally uniformly. Moreover, we have
\[
P^k(A_{k,n,h}^{K})=D_{k,n,h}^{K}(0)\to D_{\infty,k,h}^{K}(0)=\Pr(\|N(\mu_h,\Sigma_{\theta_0})\|\le K)^{a_k}>0,
\]
so $P^k(A_{k,n,h}^{K})>0$ for all sufficiently large $n$.

We now use the limiting Gaussian tilt to identify the candidate minimizer and show that $D_{k,n,h}^{K}(u)$ attains its minimum near $u_h$.
An exponential tilt by $u$ changes the mean of $N(\mu_h,\Sigma_{\theta_0})$ to $\mu_h+\Sigma_{\theta_0}u$ while leaving its covariance unchanged, so $u_h$ is the tilt that centers this Gaussian. Let $g_n(u)=\log D_{k,n,h}^{K}(u)$ and $g_\infty(u)=\log D_{\infty,k,h}^{K}(u)$. By symmetry of the cutoff ball, the tilted distribution conditional on the ball has mean zero and covariance $\Sigma_K$. Therefore, we obtain
\[
\left.\frac{\partial g_\infty(u)}{\partial u}\right|_{u=u_h}=0,\qquad
\left.\frac{\partial^2 g_\infty(u)}{\partial u\,\partial u'}\right|_{u=u_h}=a_k\Sigma_K,\qquad
g_\infty(u_h)=a_k\left(\log p_K-\frac{c_h}{2}\right).
\]
The matrix $a_k\Sigma_K$ is positive definite.
By continuity, there are $r,c>0$ such that the smallest eigenvalue of $\partial^2g_\infty(u)/\partial u\,\partial u'$ is at least $c$ whenever $\|u-u_h\|\le r$. Local uniform convergence of the Hessians then implies that, for all sufficiently large $n$, the smallest eigenvalue of $\partial^2g_n(u)/\partial u\,\partial u'$ is at least $c/2$ throughout this ball. For $\|u-u_h\|=r$, set $d=u-u_h$. Then
\[
d'\frac{\partial g_\infty(u)}{\partial u}
=d'\left\{\frac{\partial g_\infty(u)}{\partial u}-\frac{\partial g_\infty(u_h)}{\partial u}\right\}
=\int_0^1 d'\frac{\partial^2g_\infty(u_h+td)}{\partial u\,\partial u'}d\,dt
\ge c\|d\|^2=cr^2.
\]
The local uniform convergence of $\partial g_n/\partial u$ to $\partial g_\infty/\partial u$ therefore implies $d'\partial g_n(u)/\partial u>0$ on this boundary for all sufficiently large $n$. Moving from a boundary point in the inward direction $-d$ strictly decreases $g_n$, so no boundary point minimizes $g_n$ on the closed ball. Since a minimum exists on the closed ball, it is attained in the interior and satisfies $\partial g_n(u)/\partial u=0$. The Hessian lower bound and local uniform convergence of the first derivatives imply
\[
\begin{aligned}
c\|u_{k,n,h}^{K}-u_h\| &\le \left\|\frac{\partial g_\infty(u_{k,n,h}^{K})}{\partial u}\right\|\\
&= \left\|\frac{\partial g_\infty(u_{k,n,h}^{K})}{\partial u}-\frac{\partial g_n(u_{k,n,h}^{K})}{\partial u}\right\|\\
&\le \sup_{\|u-u_h\|\le r}\left\|\frac{\partial g_\infty(u)}{\partial u}-\frac{\partial g_n(u)}{\partial u}\right\|\to 0,
\end{aligned}
\]
which proves \eqref{cell:eq:rootlimit}.
The Hessian lower bound makes the covariance in \eqref{cell:eq:derivatives} at this minimizer positive definite. Thus the support of $T_{n,h}$ under the restricted reference is not contained in any affine hyperplane. All finite tilts have equivalent laws on that support, so every finite-tilt covariance is positive definite. Hence $g_n$ is strictly convex on $\mathbb R^l$, making this minimizer globally unique. Local uniform convergence of $D_{k,n,h}^{K}$ and $u_{k,n,h}^{K}\to u_h$ then proves \eqref{cell:eq:Dlimit}.

At $u=u_{k,n,h}^{K}$, \eqref{cell:eq:derivatives} gives $E_{Q_{k,n,h}^{K}}[T_{n,h}]=0$, and hence $E_{Q_{k,n,h}^{K}}[M_{k,\theta_n}]=0$ exactly.
For each $n$, the density in \eqref{cell:eq:Q} is bounded by a finite constant, so Assumption \ref{assumption:ts_local} (iv) implies individual moment integrability.
Let $F^k=P^k(\cdot\mid A_{k,n,h}^{K})$. On $A_{k,n,h}^{K}$, $\|M_{k,\theta_n}/\sqrt n\|=\|T_{n,h}\|\le a_kK$, and therefore, for every $u\in\mathbb R^l$,
\begin{align*}
D_{k,n,h}^{K}(u) &=P^k(A_{k,n,h}^{K})E_{P^k}\left[\exp\left(u' \frac{M_{k,\theta_n}}{\sqrt{n}}\right)\mid A_{k,n,h}^{K}\right] \\
&=P^k(A_{k,n,h}^{K})E_{F^k}\left[\exp\left(u' \frac{M_{k,\theta_n}}{\sqrt{n}}\right)\right].
\end{align*}
The cutoff makes this exponential moment finite for every $u$. Thus $u_{k,n,h}^{K}/\sqrt n$ is an interior minimizer of the objective in Proposition \ref{prop:ts_kl_projection}, with $\theta=\theta_n$ and reference law $F^k$. Moreover, for each $i=1,\ldots,k$,
\[
E_{F^k}\left[\|m(Y_i,\theta_n)\|\exp\left({u_{k,n,h}^{K}}'\frac{M_{k,\theta_n}}{\sqrt{n}}\right)\right]
=\frac{D_{k,n,h}^{K}(u_{k,n,h}^{K})}{P^k(A_{k,n,h}^{K})}E_{Q_{k,n,h}^{K}}[\|m(Y_i,\theta_n)\|]<\infty.
\]
Both conditions of Proposition \ref{prop:ts_kl_projection} hold, so $Q_{k,n,h}^{K}$ is the unique KL projection of $P^k(\cdot\mid A_{k,n,h}^{K})$ onto the zero-total-moment restriction.
\hfill$\square$\par

\paragraph{Proof of Lemma \ref{lemma:ts_short_lan}.}
Fix $h$ and consider a cutoff sequence $K_n(h)$ to be chosen below; write $Q_{n,h}:=Q_{n,h}^{K_n(h)}$ whenever the projection exists.
On $A_{n,h}^{K_n(h)}$, decompose the likelihood ratio as follows:
\begin{samepage}
\begin{align*}
\log\frac{dQ_{n,h}}{dP^n}
&={u_{n,n,h}^{K_n(h)}}'\frac{M_{n,\theta_n}}{\sqrt n}-\log D_{n,n,h}^{K_n(h)}\bigl(u_{n,n,h}^{K_n(h)}\bigr)\\
&=u_h'\left(\frac{M_{n,\theta_0}}{\sqrt n}+\mu_h\right)
 +\frac{c_h}{2}-\log p_{K_n(h)}+R_{1n}+R_{2n}+R_{3n},\\
\intertext{where}
R_{1n}:={}&\left(u_{n,n,h}^{K_n(h)}-u_h\right)'
\frac{M_{n,\theta_n}}{\sqrt n},\\
R_{2n}:={}&u_h'\left(\frac{M_{n,\theta_n}-M_{n,\theta_0}}{\sqrt n}-\mu_h\right),\\
R_{3n}:={}&-\left(\log D_{n,n,h}^{K_n(h)}\bigl(u_{n,n,h}^{K_n(h)}\bigr)
-\log p_{K_n(h)}+\frac{c_h}{2}\right).
\end{align*}
\end{samepage}
We now choose the cutoff sequence so that $R_{1n},R_{2n}=o_{P^n}(1)$ and $R_{3n}=o(1)$. For each fixed integer $j\ge2$, hold the cutoff $K=j^2$ fixed. Lemma \ref{cell:lem:root} implies that the projection $Q_{n,n,h}^{j^2}$ exists for all sufficiently large $n$, with multiplier $u_{n,n,h}^{j^2}\to u_h$ and log normalizer $\log D_{n,n,h}^{j^2}(u_{n,n,h}^{j^2})\to\log p_{j^2}-c_h/2$.
Thus we can choose strictly increasing integers $N_j(h)\ge j$ so that, for every $n\ge N_j(h)$,
\[
\|u_{n,n,h}^{j^2}-u_h\|\le \frac{1}{j},
\qquad
\left|\log D_{n,n,h}^{j^2}(u_{n,n,h}^{j^2})-\log p_{j^2}+\frac{c_h}{2}\right|\le \frac{1}{j},
\]
and
\begin{equation}\label{eq:ts_short_lan_cutoff_bound}
P^n\bigl((A_{n,n,h}^{j^2})^c\bigr)
\le \Pr\bigl(\|N(\mu_h,\Sigma_{\theta_0})\|>j^2\bigr) + \frac{1}{j}.
\end{equation}
For each $n$, choose $j$ such that $N_j(h)\le n<N_{j+1}(h)$ and set $K_n(h)=j^2$. Then $K_n(h)\to\infty$, and \eqref{eq:ts_short_lan_cutoff_bound} implies $P^n((A_{n,h}^{K_n(h)})^c)\to0$. The same choice yields $u_{n,n,h}^{K_n(h)}\to u_h$ and $R_{3n}\to0$.
By Assumption \ref{assumption:ts_local} (iii),
\[
\frac{M_{n,\theta_n}}{\sqrt n}-\left(\frac{M_{n,\theta_0}}{\sqrt n}+\mu_h\right)=o_{P^n}(1).
\]
Since $M_{n,\theta_0}/\sqrt n=O_{P^n}(1)$ by Assumption \ref{assumption:ts_local} (ii), we also have $M_{n,\theta_n}/\sqrt n=O_{P^n}(1)$. Together with the diagonal convergence $u_{n,n,h}^{K_n(h)}\to u_h$, this yields $R_{1n}=o_{P^n}(1)$. Assumption \ref{assumption:ts_local} (iii) likewise implies $R_{2n}=o_{P^n}(1)$. Moreover, $p_{K_n(h)}\to1$. Thus the expansion holds in $P^n$-probability without conditioning on the cutoff event. Since $u_h'\mu_h=-c_h$, we obtain
\[
\log\frac{dQ_{n,h}}{dP^n}
=u_h'\frac{M_{n,\theta_0}}{\sqrt n}-\frac{c_h}{2}+o_{P^n}(1)
=h'\Delta_{n,\theta_0}-\frac12h'I_{\theta_0}h+o_{P^n}(1).
\]
Assumption \ref{assumption:ts_local} (ii) ensures $\Delta_{n,\theta_0}\rightsquigarrow N(0,I_{\theta_0})$. The likelihood ratio therefore converges to a strictly positive lognormal variable with mean one, so Le Cam's first lemma and its converse establish mutual contiguity of $Q_{n,h}$ and $P^n$.\hfill$\square$

\medskip

\begin{Lemma}\label{cell:lem:cellsubstitution}
For fixed $a$, $K$, and $h$, use the cell partition defined in the proof of Lemma \ref{cell:lem:root}, and let $a_k=1$ for $k=n$ and $a_k=a$ for $k\in\{an,an+1\}$. Define
\[
\overline T_{v,n,h} = \frac{M_{W_v,\theta_0}}{\sqrt n}+\frac{|W_v|}{n}\mu_h,
\qquad
\overline B_{k,n,h}
=e^{u_h'\sum_{v=1}^{a_k}\overline T_{v,n,h}}
\prod_{v=1}^{a_k}\mathbf 1_{\{\|\overline T_{v,n,h}\|\le K\}}.
\]
For all sufficiently large $n$, let $\overline Q_{k,n,h}^{K}$ have density
$\overline B_{k,n,h}/E_{P^k}[\overline B_{k,n,h}]$ relative to $P^k$.
Then, for $k=n,an,an+1$,
\begin{equation}\label{cell:eq:wholecellTV}
\|Q_{k,n,h}^{K}-\overline Q_{k,n,h}^{K}\|_{\mathrm{TV}} \to 0.
\end{equation}
\end{Lemma}

\paragraph{Proof of Lemma \ref{cell:lem:cellsubstitution}.}
Fix $k\in\{n,an,an+1\}$ and define
\[
\delta_n^{\mathrm{cell}}=\max_v\|T_{v,n,h}-\overline T_{v,n,h}\|,
\qquad
\overline A_{k,n,h}^{K}=\bigcap_{v=1}^{a_k}\{\|\overline T_{v,n,h}\|\le K\}.
\]
The expansions established in the proof of Lemma \ref{cell:lem:root} imply $\delta_n^{\mathrm{cell}}=o_P(1)$.
Lemma \ref{cell:lem:partition} and $|W_v|/n\to1$ imply that $(\overline T_{v,n,h})_{v=1}^{a_k}$ converges jointly to independent $N(\mu_h,\Sigma_{\theta_0})$ random vectors. Since $\delta_n^{\mathrm{cell}}=o_P(1)$ and the joint Gaussian limit assigns zero probability to the cutoff boundary, we have
\[
A_{k,n,h}^{K}\triangle\overline A_{k,n,h}^{K}
\subseteq\left\{\min_v\left|\|\overline T_{v,n,h}\|-K\right|\le\delta_n^{\mathrm{cell}}\right\}
\qquad\text{and}\qquad
P^k(A_{k,n,h}^{K}\triangle\overline A_{k,n,h}^{K})\to0.
\]
On $A_{k,n,h}^{K}\triangle\overline A_{k,n,h}^{K}$, exactly one indicator is nonzero. The active term is therefore evaluated on its cutoff event, which bounds its exponent and hence its exponential factor uniformly. Hence, for some $C<\infty$ independent of $n$,
\[
E_{P^k}\!\left[\left|e^{{u_{k,n,h}^{K}}'T_{n,h}}\mathbf 1_{A_{k,n,h}^{K}}-e^{u_h'\sum_{v=1}^{a_k}\overline T_{v,n,h}}\mathbf 1_{\overline A_{k,n,h}^{K}}\right|\mathbf 1_{A_{k,n,h}^{K}\triangle\overline A_{k,n,h}^{K}}\right]\le C P^k(A_{k,n,h}^{K}\triangle\overline A_{k,n,h}^{K})\to0.
\]
On $A_{k,n,h}^{K}\cap\overline A_{k,n,h}^{K}$, both cell sums have norm at most $K$, so
\[
\left|{u_{k,n,h}^{K}}'T_{n,h}-u_h'\sum_{v=1}^{a_k}\overline T_{v,n,h}\right|
\le a_kK\|u_{k,n,h}^{K}-u_h\|+a_k\|u_h\|\delta_n^{\mathrm{cell}}=o_P(1).
\]
The exponents are uniformly bounded on this intersection and differ by $o_P(1)$. Hence the $L_1(P^k)$ distance between the corresponding exponential terms over this event is $o(1)$. Outside $A_{k,n,h}^{K}\cup\overline A_{k,n,h}^{K}$, both multipliers vanish. Hence we obtain
\begin{equation}\label{cell:eq:unnormalizedL1}
E_{P^k} \left[ \left|e^{{u_{k,n,h}^{K}}'T_{n,h}}\mathbf 1_{A_{k,n,h}^{K}}-
e^{u_h'\sum_{v=1}^{a_k}\overline T_{v,n,h}}\mathbf 1_{\overline A_{k,n,h}^{K}}\right| \right] \to 0.
\end{equation}
By \eqref{cell:eq:Dlimit}, the first term in \eqref{cell:eq:unnormalizedL1} has integral converging to $(e^{-c_h/2}p_K)^{a_k}>0$. Since the two terms are asymptotically equal in $L_1(P^k)$, the latter has the same limiting integral. Thus, after dividing each term by its integral, we have
\[
\left\|\frac{dQ_{k,n,h}^{K}}{dP^k}-\frac{d\overline Q_{k,n,h}^{K}}{dP^k}\right\|_{L_1(P^k)}\to0.
\]
For probability measures with densities relative to $P^k$, total variation is one half of this $L_1$ distance, proving \eqref{cell:eq:wholecellTV}.
\hfill$\square$\par

\medskip

A length-$n$ window is aligned if it starts at a cell boundary; otherwise, it crosses a cell boundary. For a nonaligned window, the marginal of $Q_{k,n,h}^{K}$ on that window is generally different from $Q_{n,n,h}^{K}$. The weight in \eqref{cell:eq:Q} is defined by the moment sums over the full cells, whereas the density of $Q_{n,n,h}^{K}$ is defined by the moment sum over the window itself. A nonaligned window contains only parts of the cells, so integrating out the exterior observations does not generally yield the single-block weight. Lemma \ref{cell:lem:decouple} below handles this by integrating out the finitely many exterior interval sums in kernel expectations, approximating them by Gaussian variables independent of the window observations without replacing those observations.

To formalize this comparison, let $W_1,\ldots,W_a$ be the cells in the partition above, and let $I_n$ be a length-$n$ window in the block.
Write $Y_{I_n}=(Y_i)_{i\in I_n}$ for the vector of observations in the window $I_n$. Define the collections of nonempty inside and outside interval pieces by
\[
\begin{aligned}
\mathcal J_n^{\mathrm{in}}&=\{W_r\cap I_n:1\le r\le a,\ W_r\cap I_n\ne\varnothing\},\\
\mathcal J_n^{\mathrm{out}}&=\{W_r\setminus I_n:1\le r\le a,\ W_r\setminus I_n\ne\varnothing\}.
\end{aligned}
\]
Thus, each $J\in\mathcal J_n^{\mathrm{in}}$ is a nonempty piece $W_r\cap I_n$ of the window, while each $J\in\mathcal J_n^{\mathrm{out}}$ is an interval outside it.
For $J\in\mathcal J_n^{\mathrm{in}}$, let $U_{n,J}=M_{J,\theta_0}/\sqrt n$, and for $J\in\mathcal J_n^{\mathrm{out}}$, let $V_{n,J}=M_{J,\theta_0}/\sqrt n$.
Collect these components into the vectors
\[
U_n=(U_{n,J})_{J\in\mathcal J_n^{\mathrm{in}}},\qquad
V_n=(V_{n,J})_{J\in\mathcal J_n^{\mathrm{out}}}.
\]
We define the normalized sum determined by $W_r$ as
\[
S_{r,n}(u,v)
=\sum_{\substack{J\in\mathcal J_n^{\mathrm{in}}\\J\subset W_r}}u_J
+\sum_{\substack{J\in\mathcal J_n^{\mathrm{out}}\\J\subset W_r}}v_J
+\frac{|W_r|}{n}\mu_h.
\]
Here $u$ and $v$ are generic vectors, with coordinates indexed by the corresponding interval pieces. Since the inside and outside intervals together partition $W_r$, we have $S_{r,n}(U_n,V_n)=\overline T_{r,n,h}$. We define the cutoff-exponential kernel by
\begin{equation}\label{cell:eq:decouple_kernel}
B_n(u,v)
=\exp\left(u_h'\sum_{r=1}^aS_{r,n}(u,v)\right)
\prod_{r=1}^a\mathbf 1_{\{\|S_{r,n}(u,v)\|\le K\}}.
\end{equation}
Thus, for $k\in\{an,an+1\}$, substituting $(U_n,V_n)$ gives
\[
B_n(U_n,V_n)=\exp\left(u_h'\sum_{r=1}^a\overline T_{r,n,h}\right)\prod_{r=1}^a\mathbf 1_{\{\|\overline T_{r,n,h}\|\le K\}}=\overline B_{k,n,h}.
\]

\begin{Lemma}\label{cell:lem:decouple}
Suppose Assumption \ref{assumption:ts_local} holds. Fix $a\ge2$, $K>0$, and $h\in\mathbb R^p$, and consider the cell partition and length-$n$ window defined above. Along a subsequence, suppose the numbers of inside and outside pieces are constant and the length of each piece divided by $n$ converges. Enumerate the outside pieces as $J_{1,n},\ldots,J_{s,n}$, and write $V_{n,j}:=M_{J_{j,n},\theta_0}/\sqrt n$ for the corresponding coordinates of $V_n$. Set
\[
t_j=\lim_n\frac{|J_{j,n}|}{n},\qquad j=1,\ldots,s.
\]
Let $V^*=(V_1^*,\ldots,V_s^*)$ be independent of $Y_{I_n}$, with mutually independent components $V_j^*\sim N(0,t_j\Sigma_{\theta_0})$. Then we have
\begin{equation}\label{cell:eq:decouple}
\sup_{|f|\le1}\left|
E_P[f(Y_{I_n})B_n(U_n,V_n)]
-E_P\left[f(Y_{I_n})\int B_n(U_n,v)\,d\mathcal L(V^*)(v)\right]
\right| \to 0.
\end{equation}
Here the supremum is over measurable functions of the entire window with $|f|\le1$.
\end{Lemma}

\paragraph{Proof of Lemma \ref{cell:lem:decouple}.}
For each $j=1,\ldots,s$, trim the first and last $d_n=\lfloor\sqrt n\rfloor$ observations from $J_{j,n}$ to obtain $\widetilde J_{j,n}$, and set $\widetilde V_{n,j}=M_{\widetilde J_{j,n},\theta_0}/\sqrt n$, taking it to be zero if the interval is empty. Write $\widetilde V_n=(\widetilde V_{n,1},\ldots,\widetilde V_{n,s})$ and $\mathcal W_n=\sigma(Y_i:i\in I_n)$. By \eqref{cell:eq:varbound}, $S_{r,n}(U_n,V_n)-S_{r,n}(U_n,\widetilde V_n)\to0$ in $L_2(P)$ for every cell.

Write $\mu_n=\mathcal L(\widetilde V_n\mid\mathcal W_n)$, $\lambda_n=\mathcal L(\widetilde V_n)$, and $\nu=\mathcal L(V^*)$. Let $d_{\mathrm{BL}}$ denote the bounded-Lipschitz metric on probability measures on $(\mathbb R^l)^s$, given by
\[
\begin{aligned}
d_{\mathrm{BL}}(\alpha,\beta)
&=\sup_{g\in\mathrm{BL}_1}\left|\int g\,d\alpha-\int g\,d\beta\right|,\\
\mathrm{BL}_1
&=\{g:(\mathbb R^l)^s\to\mathbb R:\|g\|_\infty\le1, \quad |g(x)-g(y)|\le\|x-y\| \quad\text{for all }x,y\}.
\end{aligned}
\]
By Lemma \ref{cell:lem:partition} and the negligible trimming error, $\lambda_n\rightsquigarrow\nu$, so $d_{\mathrm{BL}}(\lambda_n,\nu)\to0$. Therefore, if $d_{\mathrm{BL}}(\mu_n,\lambda_n)\to_P0$, then the triangle inequality implies
\begin{equation}\label{cell:eq:decouple_conditional_weak}
d_{\mathrm{BL}}(\mu_n,\nu)\to_P0.
\end{equation}

We now prove that $d_{\mathrm{BL}}(\mu_n,\lambda_n)\to_P0$. Fix a compact product rectangle $C=\prod_{j=1}^s C_j$ and partition each $C_j$ into finitely many rectangles of diameter at most $\varepsilon$. Their products form a finite partition of $C$. For each cell $R=R_1\times\cdots\times R_s$ in this partition, where each $R_j$ is one of the rectangles in the partition of $C_j$, set $H_{j,n}=\mathbf{1}_{\{\widetilde V_{n,j}\in R_j\}}$ for $j=1,\ldots,s$. Since each $R_j$ has diameter at most $\varepsilon$ and $s$ is fixed, each product cell $R$ has diameter at most $\sqrt{s}\,\varepsilon=O(\varepsilon)$.
For any $\mathcal W_n$-measurable $f$ with $|f|\le1$, arrange the window $I_n$ and the trimmed outside intervals in chronological order. Each successive pair of blocks is separated by at least $d_n$ observations. The variables $f(Y_{I_n})$ and $H_{j,n}$ are bounded by one and measurable with respect to their respective blocks. Applying the mixing inequality \eqref{cell:eq:mixing} successively, a telescoping argument gives
\[
\left|E_P\left[f(Y_{I_n})\prod_{j=1}^sH_{j,n}\right]-E_P[f(Y_{I_n})]\prod_{j=1}^sE_P[H_{j,n}]\right|
\le 4s\alpha_P(d_n).
\]
Applying the same argument to the outside intervals alone gives
\[
\left|P(\widetilde V_n\in R)-\prod_{j=1}^sP(\widetilde V_{n,j}\in R_j)\right|
\le 4(s-1)\alpha_P(d_n).
\]
Since $\prod_{j=1}^sH_{j,n}=\mathbf 1_{\{\widetilde V_n\in R\}}$ and $\mu_n(R)=P(\widetilde V_n\in R\mid\mathcal W_n)$, taking conditional expectations and adding and subtracting $E_P[f(Y_{I_n})]\prod_{j=1}^sP(\widetilde V_{n,j}\in R_j)$ yields
\[
\begin{aligned}
\left|E_P\left[f(Y_{I_n})\{\mu_n(R)-\lambda_n(R)\}\right]\right|
={}&\Bigg|\left\{E_P\left[f(Y_{I_n})\prod_{j=1}^sH_{j,n}\right]
-E_P[f(Y_{I_n})]\prod_{j=1}^sE_P[H_{j,n}]\right\}\\
&\quad+E_P[f(Y_{I_n})]\left\{\prod_{j=1}^sP(\widetilde V_{n,j}\in R_j)-P(\widetilde V_n\in R)\right\}\Bigg|\\
&\le 4s\alpha_P(d_n)+4(s-1)\left|E_P[f(Y_{I_n})]\right|\alpha_P(d_n)\\
&\le (8s-4)\alpha_P(d_n).
\end{aligned}
\]
Taking $f=\operatorname{sgn}\{\mu_n(R)-\lambda_n(R)\}$ in the preceding inequality yields
\[
E_P|\mu_n(R)-\lambda_n(R)|\le (8s-4)\alpha_P(d_n).
\]

Using this same partition, every function in the unit bounded-Lipschitz class can be uniformly approximated on $C$, with error $O(\varepsilon)$, by a step function whose coefficients have absolute value at most one. Therefore,
\[
E_P [d_{\mathrm{BL}}(\mu_n,\lambda_n)]
\le C_0\varepsilon+2\lambda_n(C^c)
+\sum_{R\text{ in the partition}}E_P|\mu_n(R)-\lambda_n(R)|.
\]
The number of cells is fixed when $C$ and $\varepsilon$ are fixed, and $\lambda_n$ is tight by Lemma \ref{cell:lem:partition}. Thus the mixing-error sum vanishes as $n\to\infty$; then enlarge $C$ and let $\varepsilon\downarrow0$. This proves $d_{\mathrm{BL}}(\mu_n,\lambda_n)\to_P0$.

Since $d_{\mathrm{BL}}$ metrizes weak convergence (see, e.g., \citealt{van_wel1996}), \eqref{cell:eq:decouple_conditional_weak} implies that $\mu_n$ converges weakly in probability to $\nu$. Since $\nu$ is nonrandom, Slutsky's theorem in the product space gives the joint convergence $(U_n,\mu_n)\rightsquigarrow(U,\nu)$.
Along the stated subsequence, $S_{r,n}$ converge to affine limit maps, and each limiting full-cell sum under the product law of $U$ and $V^*$ is $N(\mu_h,\Sigma_{\theta_0})$. Thus the cutoff boundaries have probability zero. By the extended continuous mapping theorem \citep[Theorem~1.11.1]{van_wel1996},
$\int B_n(U_n,v)\,d\mu_n(v)$ and $\int B_n(U_n,v)\,d\nu(v)$ converge jointly in distribution to the same limit. Since both are uniformly bounded, their expected absolute difference vanishes:
\[
E_P\left|\int B_n(U_n,v)\,d\mu_n(v)-\int B_n(U_n,v)\,d\nu(v)\right|\to0.
\]

It remains to undo the trimming. Put $\omega_n=\max_r\|S_{r,n}(U_n,V_n)-S_{r,n}(U_n,\widetilde V_n)\|$. For fixed $\delta>0$, the cutoff indicators agree whenever $\omega_n\le\delta$ and every $\|S_{r,n}(U_n,V_n)\|$ is more than $\delta$ from $K$. On this event the exponential factor is Lipschitz on the support of the kernel. Consequently,
\begin{align*}
E_P\bigl[|B_n(U_n,V_n)-B_n(U_n,\widetilde V_n)|\bigr]
&\le C\,E_P[\omega_n]+C\,P(\omega_n>\delta) \\
&\quad+C\sum_{r=1}^a
P\!\left(\left|\|S_{r,n}(U_n,V_n)\|-K\right|\le\delta\right).
\end{align*}
The first two terms vanish as $n\to\infty$. Since the inside and outside pieces partition each cell, Lemma \ref{cell:lem:partition} gives $S_{r,n}(U_n,V_n)\rightsquigarrow N(\mu_h,\Sigma_{\theta_0})$; thus the limsup of the last term vanishes as $\delta\downarrow0$.

For any $\mathcal W_n$-measurable $f$ with $|f|\le1$, conditional expectation and the preceding bounds now yield
\[
\begin{aligned}
&\left|E_P[f(Y_{I_n})B_n(U_n,V_n)]
-E_P\left[f(Y_{I_n})\int B_n(U_n,v)\,d\nu(v)\right]\right|\\
&\quad\le E_P|B_n(U_n,V_n)-B_n(U_n,\widetilde V_n)|
+E_P\left|\int B_n(U_n,v)\,d\mu_n(v)-\int B_n(U_n,v)\,d\nu(v)\right|\to0.
\end{aligned}
\]
The bound is independent of $f$, proving \eqref{cell:eq:decouple}.
\hfill$\square$\par

\medskip

We identify the limit of $d\mathcal L_{\overline Q_{k,n,h}^{K}}(Y_{I_n})/dP^n$, the likelihood ratio of the $n$-observation window under $\overline Q_{k,n,h}^{K}$. Since each partition cell has at least $n$ observations, the window intersects at most two cells, and any two intersected cells are adjacent. In the Gaussian limit, factors from cells disjoint from the window integrate to their normalizers and cancel against the corresponding factors in the full-block normalizer. Thus, it suffices to analyze two adjacent cells $W_{1,n}$ and $W_{2,n}$, with the one-cell cases as endpoints.

Let $I_n$ denote the window and retain the collections $\mathcal J_n^{\mathrm{in}}$ and $\mathcal J_n^{\mathrm{out}}$ defined above. For $j=1,2$, set
\[
\mathcal J_{j,n}^{\mathrm{in}}=\{J\in\mathcal J_n^{\mathrm{in}}:J\subset W_{j,n}\},\qquad
\mathcal J_{j,n}^{\mathrm{out}}=\{J\in\mathcal J_n^{\mathrm{out}}:J\subset W_{j,n}\}.
\]
Suppose along a subsequence that $n^{-1}\sum_{J\in\mathcal J_{1,n}^{\mathrm{in}}}|J|\to t$. Let $s_j$ denote fixed possible values of the normalized inside sums $\sum_{J\in\mathcal J_{j,n}^{\mathrm{in}}}U_{n,J}$. The normalized exterior sums $\sum_{J\in\mathcal J_{j,n}^{\mathrm{out}}}V_{n,J}$ converge jointly to independent Gaussian vectors $Z_1\sim N(0,(1-t)\Sigma_{\theta_0})$ and $Z_2\sim N(0,t\Sigma_{\theta_0})$; empty-piece sums are understood to be zero.
Integrating out the exterior moment sums gives the limiting likelihood ratio of the window relative to $P^n$:
\begin{equation}\label{cell:eq:kernel_integral}
\begin{aligned}
g_{K,h,t}(s_1,s_2)
&=\frac{1}{(e^{-c_h/2}p_K)^2}
\int_{\mathbb R^l}\!\int_{\mathbb R^l}
e^{u_h^{\prime}(s_1+s_2+z_1+z_2+2\mu_h)}
\mathbf 1_{\{\|s_1+z_1+\mu_h\|\le K\}}
\mathbf 1_{\{\|s_2+z_2+\mu_h\|\le K\}}\\[-2pt]
&\qquad\qquad\qquad\times
\mathcal N(dz_2;0,t\Sigma_{\theta_0})\,
\mathcal N(dz_1;0,(1-t)\Sigma_{\theta_0}).
\end{aligned}
\end{equation}
Since $u_h=-\Sigma_{\theta_0}^{-1}\mu_h$ and $c_h=u_h^{\prime}\Sigma_{\theta_0}u_h$, applying the Gaussian tilting identity
\[
e^{u_h^{\prime}z}\mathcal N(dz;0,s\Sigma_{\theta_0})
=e^{sc_h/2}\mathcal N(dz;-s\mu_h,s\Sigma_{\theta_0})
\]
to the two integrals in \eqref{cell:eq:kernel_integral} gives
\begin{equation}\label{cell:eq:kernel}
\begin{aligned}
g_{K,h,t}(s_1,s_2)
&=\frac{e^{u_h^{\prime}(s_1+s_2+2\mu_h)+c_h/2}
 p_{1-t,K}(s_1+t\mu_h)p_{t,K}(s_2+(1-t)\mu_h)}{e^{-c_h}p_K^2}\\
&=e^{u_h^{\prime}(s_1+s_2)-c_h/2}
\frac{p_{1-t,K}(s_1+t\mu_h)p_{t,K}(s_2+(1-t)\mu_h)}{p_K^2},
\end{aligned}
\end{equation}
where
\[
p_{s,K}(z)=\Pr(\|z+N(0,s\Sigma_{\theta_0})\|\le K),
\]
with $p_{0,K}(z)=\mathbf 1_{\{\|z\|\le K\}}$.
For a window contained in one cell, the limiting likelihood ratio relative to $P^n$, evaluated at $z=n^{-1/2}M_{n,\theta_0}$, is
\begin{equation}\label{cell:eq:shortkernel}
g^{\mathrm{short}}_{K,h}(z)
=e^{u_h'z-c_h/2}\frac{\mathbf 1_{\{\|z+\mu_h\|\le K\}}}{p_K}.
\end{equation}
At $t=0$ or $t=1$, formula \eqref{cell:eq:kernel} cancels one factor $p_K$ and reduces to \eqref{cell:eq:shortkernel} on the nonzero component.
For fixed $K,H$, the likelihood-ratio functions in \eqref{cell:eq:kernel} and \eqref{cell:eq:shortkernel} are uniformly bounded over $t\in[0,1]$, $s_1,s_2,z\in\mathbb R^l$, and $\|h\|\le H$.

\begin{Lemma}\label{cell:lem:interior}
Under Assumption \ref{assumption:ts_local}, for fixed $a\ge2$, $K>0$, and $h\in\mathbb R^p$,
\begin{equation}\label{cell:eq:TVfinite}
\limsup_{n\to\infty}
\max_{k\in\{an,an+1\}}\ \max_{1\le r\le k-n+1}
\left\|(Q_{k,n,h}^{K})^{r:r+n-1}-Q_{n,h}^K\right\|_{\mathrm{TV}}
\le\varepsilon_K,
\end{equation}
where $\varepsilon_K=(1-p_K^2)+(1-p_K)\to0$ as $K\to\infty$.
\end{Lemma}
\paragraph{Proof of Lemma \ref{cell:lem:interior}.}
Fix $h$ and choose an increasing sequence $n\to\infty$ along which the maxima in \eqref{cell:eq:TVfinite} converge to their limsup; for each, choose a maximizing block length $k_n$ and window. Since $a$ is fixed, only finitely many block-length and cell configurations are possible, so one occurs infinitely often. Retain those indices. If the window intersects two cells, compactness of $[0,1]$ lets us retain indices for which its fraction $t_n$ in the first cell converges to some $t\in[0,1]$. A window contained in one cell is covered by $t=0$ or $1$. If $k=an+1$ and the window lies in the final length-$(n+1)$ cell, its single excess observation is negligible after normalization, so this is also an endpoint case of \eqref{cell:eq:kernel}.

By Lemma \ref{cell:lem:cellsubstitution}, for $k=n,an,an+1$,
\[
\|Q_{k,n,h}^{K}-\overline Q_{k,n,h}^{K}\|_{\mathrm{TV}}\to0.
\]
For $k\in\{an,an+1\}$, the same convergence holds for every length-$n$ window marginal.
Write $\mathcal L_{\overline Q_{k,n,h}^{K}}(Y_{I_n})$ for the distribution of the window vector $Y_{I_n}$ under $\overline Q_{k,n,h}^{K}$. Because $U_n$ is determined by $Y_{I_n}$, choose in Lemma \ref{cell:lem:decouple}
\[
f(Y_{I_n})=\operatorname{sgn}\left\{E_{P^k}[B_n(U_n,V_n)\mid Y_{I_n}]-\int B_n(U_n,v)\,d\mathcal L(V^*)(v)\right\},
\]
with $\operatorname{sgn}(0)=0$. By the law of iterated expectations, we have
\begin{equation}\label{cell:eq:window_decouple_L1}
\begin{aligned}
&E_{P^k}[f(Y_{I_n})B_n(U_n,V_n)]-E_{P^k}\left[f(Y_{I_n})\int B_n(U_n,v)\,d\mathcal L(V^*)(v)\right]\\
&=E_{P^n}\left[f(Y_{I_n})\left\{E_{P^k}[B_n(U_n,V_n)\mid Y_{I_n}]-\int B_n(U_n,v)\,d\mathcal L(V^*)(v)\right\}\right]\\
&=E_{P^n}\left|E_{P^k}[B_n(U_n,V_n)\mid Y_{I_n}]-\int B_n(U_n,v)\,d\mathcal L(V^*)(v)\right| \to 0.
\end{aligned}
\end{equation}
Also, by Lemma \ref{cell:lem:root},
\[
E_{P^k}[\overline B_{k,n,h}]\to(e^{-c_h/2}p_K)^{a_k}>0,\qquad
 a_k=\begin{cases}1,&k=n,\\a,&k\in\{an,an+1\}.\end{cases}
\]
For $j=1,2$, let $\Xi_{j,n}:=\sum_{J\in\mathcal J_{j,n}^{\mathrm{in}}}U_{n,J}$. Then $\Xi_{1,n} + \Xi_{2,n}=n^{-1/2}\sum_{i\in I_n}m(Y_i,\theta_0)$.
Along the selected subsequence, $(\Xi_{1,n},\Xi_{2,n})\rightsquigarrow(X,Y)$, where $X\sim N(0,t\Sigma_{\theta_0})$ and $Y\sim N(0,(1-t)\Sigma_{\theta_0})$ are independent. By Lemma \ref{cell:lem:decouple} and \eqref{cell:eq:window_decouple_L1},
\begin{equation}\label{cell:eq:window_gaussian_approx}
\left\|
\frac{d\mathcal L_{\overline Q_{k,n,h}^{K}}(Y_{I_n})}{dP^n}
-\frac{\int B_n(U_n,v)\,d\mathcal L(V^*)(v)}{E_{P^k}[\overline B_{k,n,h}]}
\right\|_{L_1(P^n)} \to 0,\qquad k\in\{an,an+1\}.
\end{equation}
Integrating these sums gives the limiting two-cell kernel in \eqref{cell:eq:kernel_integral}--\eqref{cell:eq:kernel}. The joint partition CLT, uniform boundedness, and the zero limiting probability of the cutoff boundary then yield
\begin{equation*}
\begin{aligned}
\left\|
\frac{d\mathcal L_{\overline Q_{k,n,h}^{K}}(Y_{I_n})}{dP^n}
-g_{K,h,t}(\Xi_{1,n}, \Xi_{2,n})
\right\|_{L_1(P^n)}&\to0, && k\in\{an,an+1\},\\
\left\|
\frac{d\overline Q_{n,n,h}^{K}}{dP^n}
-g^{\mathrm{short}}_{K,h}\!\left(\frac{M_{n,\theta_0}}{\sqrt n}\right)
\right\|_{L_1(P^n)}&\to0.
\end{aligned}
\end{equation*}
Applying the same convergence argument to the absolute difference of the kernels gives
\[
E_{P^n}\left[\left|
g_{K,h,t}(\Xi_{1,n}, \Xi_{2,n})
-g^{\mathrm{short}}_{K,h}(\Xi_{1,n} + \Xi_{2,n})
\right| \right]
\to
E\left[ \left|g_{K,h,t}(X,Y)-g^{\mathrm{short}}_{K,h}(X+Y)\right| \right].
\]
At $t=0$ or $1$, one Gaussian component is degenerate, but the nondegenerate component assigns zero probability to the indicator boundary. Thus the endpoint discontinuities do not affect either convergence.

The kernels \eqref{cell:eq:kernel} and \eqref{cell:eq:shortkernel} are window marginals of the same unconditioned tilted Gaussian law, conditioned respectively on the two cell events and the window event. The two cell events are independent and each has probability $p_K$; the window event has probability $p_K$. Conditioning on an event of probability $q$ changes the full law in total variation by $1-q$, and taking a window marginal cannot increase total variation. Thus, by the triangle inequality,
\[
\frac12 E\left|g_{K,h,t}(X,Y)-g^{\mathrm{short}}_{K,h}(X+Y)\right|
\le (1-p_K^2)+(1-p_K)=\varepsilon_K.
\]
At $t=0$ or $1$, the two limiting likelihood ratios coincide by the endpoint relation following \eqref{cell:eq:kernel}, so the left-hand side is zero.
Combining the two $L_1$ approximations with Lemma \ref{cell:lem:cellsubstitution}, the outer terms in the triangle inequality for the original marginals vanish. Hence the limsup in \eqref{cell:eq:TVfinite} is at most $\varepsilon_K$.
\hfill$\square$\par

\paragraph{Proof of Theorem \ref{thm:ts_fixed_reference}.}
Fix $h\ne0$ and abbreviate $a_n(h)$, $K_n(h)$, and $q_n(h)$ by $a_n$, $K_n$, and $q_n$.

For each integer $j\ge2$, fix $a=j$ cells and cutoff $K=j^2$.
By Lemma \ref{cell:lem:root}, the projections $Q_{k,n,h}^{j^2}$ exist for $k\in\{n,nj,nj+1\}$ once $n$ is sufficiently large. Lemma \ref{cell:lem:interior} then implies the following bound for all sufficiently large $n$:
\begin{equation}\label{cell:eq:stageTV}
\max_{k\in\{nj,nj+1\}}\ \max_{1\le r\le k-n+1}
\left\|(Q_{k,n,h}^{j^2})^{r:r+n-1}-Q_{n,h}^{j^2}\right\|_{\mathrm{TV}}
\le \varepsilon_{j^2}+\frac1j.
\end{equation}
For the short block $k=n$, the limits \eqref{cell:eq:rootlimit}--\eqref{cell:eq:Dlimit} and the cutoff-event convergence in the proof of Lemma \ref{cell:lem:root} imply that, for all sufficiently large $n$,
\[
\|u_{n,n,h}^{j^2}-u_h\|\le\frac1j,
\qquad
\left|\log D_{n,n,h}^{j^2}\bigl(u_{n,n,h}^{j^2}\bigr)-\log p_{j^2}+\frac{c_h}{2}\right|\le\frac1j,
\]
and
\[
P^n\bigl((A_{n,n,h}^{j^2})^c\bigr)
\le \Pr\bigl(\|N(\mu_h,\Sigma_{\theta_0})\|>j^2\bigr)+\frac1j.
\]
Choose a strictly increasing sequence $N_j(h)\ge j$ large enough that, for every $n\ge N_j(h)$, the projections exist and all these bounds hold.

For each sufficiently large $n$, choose $j$ such that $N_j(h)\le n<N_{j+1}(h)$, and set $a_n=j$, $K_n=j^2$, and $q_n=nj$.
Then $j\to\infty$, so $a_n\to\infty$ and $q_n/n\to\infty$.
By \eqref{cell:eq:stageTV}, every length-$n$ window marginal of either long-block law is within $\varepsilon_{K_n}+1/a_n$ in total variation of $Q_{n,h}:=Q_{n,n,h}^{K_n}$.
Consequently, the average discrepancy $\delta_n$ in \eqref{eq:ts_stationarization_interior_stability} tends to zero.
The multiplier, log-normalizer, and cutoff bounds above are the diagonal conditions used in the proof of Lemma \ref{lemma:ts_short_lan}; hence
\[
\log\frac{dQ_{n,h}}{dP^n}
=h'\Delta_{n,\theta_0}-\frac12h'I_{\theta_0}h+o_{P^n}(1),
\]
and $Q_{n,h}$ and $P^n$ are mutually contiguous.

For $k\in\{q_n,q_n+1\}$, the first-order conditions for the KL projections give
$E_{Q_{k,n,h}^{K_n}}[M_{k,\theta_n}]=0$ exactly.
Their densities relative to $P^k$ are bounded for each $n$, so their individual moments are integrable.
Lemma \ref{lemma:ts_stationarization} therefore gives a stationary regenerative process $R_{n,h}$ satisfying the moment restriction exactly at $\theta_n$.

Apply Theorem \ref{thm:stationarization_transfer} with target block law $Q_{n,h}$ and cycle lengths $q_n,q_n+1$.
The conditions established above imply that $R_{n,h}^n$ and $P^n$ are mutually contiguous and
\[
\log\left(\frac{dR_{n,h}^{n,ac}/dP^n}{dQ_{n,h}/dP^n}\right)=o_{P^n}(1).
\]
Combining this with the short-block LAN expansion yields
\[
\log\frac{dR_{n,h}^{n,ac}}{dP^n}
=h'\Delta_{n,\theta_0}-\frac12h'I_{\theta_0}h+o_{P^n}(1),
\]
which proves the claim for $h\ne0$.
For $h=0$, $R_{n,0}=P$ and the claim is immediate.
For any fixed finite collection $h_1,\ldots,h_J$, these expansions hold jointly since the central sequence $\Delta_{n,\theta_0}$ is common to all directions and the finitely many $o_{P^n}(1)$ remainders vanish jointly by a finite union bound.
\hfill$\square$

\section{Local Identification}\label{appendix:ts_local_identification}

We first establish total-variation convergence of the one-observation marginals under contiguity. 

\begin{Lemma}\label{lemma:ts_marginal_convergence}
Let $P$ be a strictly stationary, strongly mixing process law, with $k$-observation marginal $P^k$.
For each $n$, let $\widetilde Q_n$ be a strictly stationary process law, with $k$-observation marginal $\widetilde Q_n^k$.
Suppose $\widetilde Q_n^n$ is contiguous to $P^n$. Then we have
\[
\|\widetilde Q_n^1-P^1\|_{\mathrm{TV}}\to0.
\]
\end{Lemma}

\paragraph{Proof of Lemma \ref{lemma:ts_marginal_convergence}.}
Choose measurable sets $B_n\subset\mathcal Y$ such that
\[
\|\widetilde Q_n^1-P^1\|_{\mathrm{TV}}
\le |\widetilde Q_n^1(B_n)-P^1(B_n)|+n^{-1}.
\]
Put $f_n=\mathbf 1_{B_n}$ and $\bar f_n=n^{-1}\sum_{i=1}^n f_n(Y_i)$.
The strong-mixing covariance inequality for bounded functions gives
\[
\operatorname{Var}_{P^n}(\bar f_n)
\le \frac1n+\frac8n\sum_{r=1}^{n-1}\alpha_P(r)\to0,
\]
where convergence follows from $\alpha_P(r)\to0$ by Ces\`aro averaging.
Thus $\bar f_n-P^1(B_n)\to0$ in $P^n$-probability, and contiguity transfers this convergence to $\widetilde Q_n^n$-probability.
Since the difference is bounded by one, $E_{\widetilde Q_n^n}|\bar f_n-P^1(B_n)|\to0$.
Stationarity of the alternatives gives $E_{\widetilde Q_n^n}\bar f_n=\widetilde Q_n^1(B_n)$, so we have
\[
|\widetilde Q_n^1(B_n)-P^1(B_n)|
\le E_{\widetilde Q_n^n}|\bar f_n-P^1(B_n)|\to0
\]
and the result follows.
\hfill$\square$

\medskip

Lemma \ref{lemma:ts_marginal_convergence} gives total-variation convergence of the one-observation marginals. The next lemma records its implication for local identification under bounded smooth moments.

\begin{Lemma}\label{lemma:ts_marginal_identification}
Suppose $\|Q_n^1-P^1\|_{\mathrm{TV}}\to0$, and that $m$ is continuously differentiable in $\theta$ on a neighborhood $U$ of $\theta_0$, with $m$ and its derivative uniformly bounded over $y\in\mathcal Y$ and $\theta\in U$.
Define $\mu_P(\theta)=E_{P^1}[m(Y,\theta)]$ and $\mu_n(\theta)=E_{Q_n^1}[m(Y,\theta)]$.
If $G_0=\left.\frac{\partial\mu_P(\theta)}{\partial\theta'}\right|_{\theta=\theta_0}$ has full column rank, then there is a fixed open ball $V$ centered at $\theta_0$, with $\overline V\subset U$, on which $\mu_n$ is injective for all sufficiently large $n$.
In particular, any sequence $\theta_n\to\theta_0$ satisfying $\mu_n(\theta_n)=0$ is eventually the unique root in $V$.
\end{Lemma}

\paragraph{Proof of Lemma \ref{lemma:ts_marginal_identification}.}
Let $\|\cdot\|_{\mathrm{op}}$ denote the operator norm induced by the Euclidean norms.
Suppose that $\left\|\frac{\partial m(y,\theta)}{\partial\theta'}\right\|_{\mathrm{op}}<B<\infty$ for all $(y,\theta)\in\mathcal Y\times U$.
Boundedness and continuous differentiability justify differentiation under each expectation and imply continuity of the resulting derivatives.
The total-variation bound then gives
\[
\sup_{\theta\in U}
\left\|\frac{\partial\mu_n(\theta)}{\partial\theta'}-\frac{\partial\mu_P(\theta)}{\partial\theta'}\right\|_{\mathrm{op}}
\le 2B\|Q_n^1-P^1\|_{\mathrm{TV}}\to0.
\]
Let $s_0=\inf_{\|v\|=1}\|G_0v\|>0$.
Continuity of $\partial\mu_P(\theta)/\partial\theta'$ at $\theta_0$ allows a fixed ball $V$ with $\overline V\subset U$ such that
\[
\sup_{\theta\in V}\left\|\frac{\partial\mu_P(\theta)}{\partial\theta'}-G_0\right\|_{\mathrm{op}}\le s_0/4.
\]
For all sufficiently large $n$, therefore,
\[
\sup_{\theta\in V}\left\|\frac{\partial\mu_n(\theta)}{\partial\theta'}-G_0\right\|_{\mathrm{op}}\le s_0/2.
\]
For $\theta,\widetilde\theta\in V$, convexity and integration along the line segment give
\[
\mu_n(\theta)-\mu_n(\widetilde\theta)
=G_0(\theta-\widetilde\theta)
+\int_0^1\left(\frac{\partial\mu_n(\widetilde\theta+t(\theta-\widetilde\theta))}{\partial\theta'}-G_0\right)
(\theta-\widetilde\theta)\,dt.
\]
Consequently,
\[
\|\mu_n(\theta)-\mu_n(\widetilde\theta)\|
\ge \frac{s_0}{2}\|\theta-\widetilde\theta\|,
\]
which proves injectivity. Since $\theta_n\in V$ eventually and its moment restriction holds exactly, it is the unique root there.
\hfill$\square$

For unbounded moments, we maintain Assumption \ref{assumption:ts_identification} (ii) as a high-level condition; Assumption \ref{assumption:ts_local} alone does not imply it.

\section{Proofs of Efficiency Results for Moment-Compatible LAN Families}\label{appendix:ts_universal_lan}

\paragraph{Proof of Corollary \ref{cor:ts_fixed_attainment}.}
Sufficiency follows from Le Cam's third lemma.
For necessity, suppose that $T_n$ is regular relative to the fixed-reference alternatives and attains the convolution bound.
Set $X_n=\sqrt n(T_n-\theta_0)$ and $D_n=I_{\theta_0}^{-1}\Delta_{n,\theta_0}$.
Under $P^n=\bar P_{n,0}$, regularity and attainment imply $X_n\rightsquigarrow N(0,I_{\theta_0}^{-1})$.
The sequence $\Delta_{n,\theta_0}$ is tight by Theorem \ref{thm:ts_fixed_reference}.
From any subsequence, select a further subsequence such that
\[
(X_n,\Delta_{n,\theta_0})\rightsquigarrow(X,\Delta_{\theta_0})
\quad\text{under }P^n,
\]
where $X\sim N(0,I_{\theta_0}^{-1})$ and $\Delta_{\theta_0}\sim N(0,I_{\theta_0})$.
Fix $h\in\mathbb R^p$ and consider the alternative $\bar P_{n,h}$.
By Theorem \ref{thm:ts_fixed_reference}, its likelihood ratio has the LAN expansion
\[
\log\frac{d\bar P_{n,h}^{ac}}{dP^n}
=h'\Delta_{n,\theta_0}-\frac{1}{2} h'I_{\theta_0}h+o_{P^n}(1).
\]
Le Cam's third lemma therefore gives, for every $t\in\mathbb R^p$,
\[
\lim_{n\to\infty}E_{\bar P_{n,h}}\left[e^{it'X_n}\right]
=E\left[\exp\left(it'X+h'\Delta_{\theta_0}-\frac{1}{2}h'I_{\theta_0}h\right)\right].
\]
By regularity, under $\bar P_{n,h}$, $X_n-h=\sqrt n(T_n-\psi(\bar P_{n,h}))$ has the same limit as $X_n$ under $P^n$, namely $N(0,I_{\theta_0}^{-1})$.
Hence $X_n\rightsquigarrow N(h,I_{\theta_0}^{-1})$ under $\bar P_{n,h}$.
Equating characteristic functions gives
\[
E\left[\exp\left(it'X+h'\Delta_{\theta_0}-\frac{1}{2} h'I_{\theta_0}h\right)\right]
=\exp\left(it'h-\frac{1}{2}t'I_{\theta_0}^{-1}t\right),
\qquad t\in\mathbb{R}^p.
\]
Equivalently,
\[
E\left[\exp(it'X + h'\Delta_{\theta_0})\right]
=\exp\left(\frac{1}{2} h'I_{\theta_0}h+it'h-\frac{1}{2}t'I_{\theta_0}^{-1}t\right).
\]
Since $\Delta_{\theta_0}\sim N(0,I_{\theta_0})$, the right-hand side is
\[
E\left[\exp\left(it'I_{\theta_0}^{-1}\Delta_{\theta_0}+h'\Delta_{\theta_0}\right)\right].
\]
Thus $(X,\Delta_{\theta_0})$ and $(I_{\theta_0}^{-1}\Delta_{\theta_0},\Delta_{\theta_0})$ have the same joint Fourier--Laplace transform.
Uniqueness of this transform implies $X=I_{\theta_0}^{-1}\Delta_{\theta_0}$ almost surely.
Every subsequence therefore has a further subsequence along which
$X_n-D_n\rightsquigarrow0$, implying $X_n-D_n=o_{P^n}(1)$.
\hfill$\square$

\paragraph{Proof of Proposition \ref{prop:ts_mc_condition_iv}.}
Set $Z_n=M_{n,\theta_0}/\sqrt{n}$. Since $\theta_n \to \theta_0$, it eventually lies in $U$.
By conditions (i)--(iii), the mean-value theorem and stationarity give
\[
E_{P^\star_{n,g}} \left[\left\|\frac{M_{n,\theta_n}-M_{n,\theta_0}}{\sqrt n}\right\| \right]
\leq \sqrt n\|\theta_n-\theta_0\|
E_{P^\star_{n,g}}\left[\sup_{\theta\in U}\left\|\frac{\partial m(Y_1,\theta)}{\partial\theta'}\right\|\right] \to 0.
\]
Exact moment centering then implies
\[
\|E_{P^\star_{n,g}}[Z_n]\|
=\left\|E_{P^\star_{n,g}}\left[\frac{M_{n,\theta_0}-M_{n,\theta_n}}{\sqrt n}\right]\right\|
\leq E_{P^\star_{n,g}}\left[\left\|\frac{M_{n,\theta_n}-M_{n,\theta_0}}{\sqrt n}\right\| \right] \to 0.
\]
By the mixing covariance inequality and conditions (ii)--(iii), for some finite constant $C_g$,
\[
\sup_n E_{P^\star_{n,g}}\left[\|Z_n-E_{P^\star_{n,g}}[Z_n]\|^2\right]
\le C_g\left(1+\sum_{r=1}^\infty\alpha_g(r)^{\delta/(2+\delta)}\right)<\infty.
\]
Thus $\{Z_n\}$ is uniformly integrable under $P^\star_{n,g}$.
The LAN likelihood ratio between $P^\star_{n,g}$ and $P^n$ converges under $P^n$ to a positive limit with mean one, so Le Cam's first lemma gives mutual contiguity; because the likelihood ratio is for the absolutely continuous component, the mean-one limit also implies that the singular mass vanishes.
Le Cam's third lemma then gives the limit of $Z_n$ under $P^\star_{n,g}$ as the Gaussian tilt $Z+\operatorname{Cov}[Z,\Delta_g]$.
Uniform integrability therefore yields
\[
0=\lim_n E_{P^\star_{n,g}}[Z_n]=E[Z]+\operatorname{Cov}[Z,\Delta_g]=\operatorname{Cov}[Z,\Delta_g],
\]
which proves condition (d).
\hfill$\square$

\paragraph{Proof of Lemma \ref{lemma:ts_universal_moment_score}.}
For an arbitrary $g\in\mathcal G_*$, set $h=\dot\psi(g)$ and $r=g-g_h$, where $g_h$ is the benchmark direction from condition (b). Then $\dot\psi(r)=0$. By condition (d), $\operatorname{Cov}[Z,\Delta_r]=0$. Condition (b) gives $\Delta_{g_h}=h'\Delta_{\theta_0}$ in the Gaussian limit, and the baseline moment CLT implies
\[
\operatorname{Cov}[Z,\Delta_{g_h}]
=\operatorname{Cov}[Z,h'\Delta_{\theta_0}]
=-G_0h,
\]
since $\Delta_{\theta_0}=-G_0'\Sigma_{\theta_0}^{-1}Z$. Linearity of the LAN central process now yields \eqref{eq:ts_universal_moment_score}.
\hfill$\square$

\paragraph{Proof of Theorem \ref{thm:ts_universal_lan}.}
Let $\Delta_{\theta_0}=-G_0'\Sigma_{\theta_0}^{-1}Z$
denote the Gaussian limit of $\Delta_{n,\theta_0}$.
By Lemma \ref{lemma:ts_universal_moment_score} and condition (d), for every $g\in\mathcal G_*$,
\begin{equation}\label{eq:ts_universal_cross_covariance}
\operatorname{Cov}[\Delta_{\theta_0},\Delta_g]
=-G_0'\Sigma_{\theta_0}^{-1}\operatorname{Cov}[Z,\Delta_g]
=I_{\theta_0}\dot\psi(g).
\end{equation}
Let $e_j$ be the $j$th coordinate vector in $\mathbb R^p$ and define
\[
v_j=g_{I_{\theta_0}^{-1}e_j},\qquad j=1,\ldots,p.
\]
By condition (b), the Gaussian central variable indexed by $v_j$ is $\Delta_{v_j}=(I_{\theta_0}^{-1}e_j)'\Delta_{\theta_0}$.
The LAN information identity gives, for every $v,g\in\mathcal G_*$,
\[
\operatorname{Cov}[\Delta_v,\Delta_g]=\langle v,g\rangle_{\mathcal{G}_*}.
\]
Using \eqref{eq:ts_universal_cross_covariance}, we therefore obtain
\[
\langle v_j,g\rangle_{\mathcal{G}_*}
=\operatorname{Cov}[\Delta_{v_j},\Delta_g]
=e_j'I_{\theta_0}^{-1}I_{\theta_0}\dot\psi(g)
=\dot\psi_j(g).
\]
Thus $v_1,\ldots,v_p$ are the Riesz representers of the parameter derivative.
Their covariance matrix is
\[
\bigl(\langle v_j,v_k\rangle_{\mathcal{G}_*}\bigr)_{j,k=1}^p
=I_{\theta_0}^{-1}.
\]
The convolution and local asymptotic minimax conclusions now follow from the standard LAN efficiency theorems.
\hfill$\square$

\paragraph{Proof of Corollary \ref{cor:ts_efficiency_characterization}.}
Suppose first that $T_n$ satisfies \eqref{eq:ts_gmm_linearity}.
By \eqref{eq:ts_universal_cross_covariance},
\[
\operatorname{Cov}[I_{\theta_0}^{-1}\Delta_{\theta_0},\Delta_g]
=\dot\psi(g),\qquad g\in\mathcal G_*.
\]
Thus, by the same Le Cam third-lemma argument as in the sufficiency proof of Corollary \ref{cor:ts_fixed_attainment}, $T_n$ is regular along the moment-compatible family and attains the convolution and finite-set local asymptotic minimax bounds.

Conversely, suppose that $T_n$ is regular and attains the convolution bound over the moment-compatible family.
For each $h\in\mathbb R^p$, condition (b) of Definition \ref{def:ts_mc_lan_family} supplies a benchmark direction $g_h$.
Its LAN score satisfies $\Delta_{n,g_h}=h'\Delta_{n,\theta_0}+o_{P^n}(1)$, and its information is $\|g_h\|_{\mathcal G_*}^2=\operatorname{Var}(h'\Delta_{\theta_0})=h'I_{\theta_0}h$.
Hence the likelihood ratio along this benchmark subfamily has the same LAN expansion as in Theorem \ref{thm:ts_fixed_reference}:
\[
\log\frac{dP_{n,g_h}^{\star,ac}}{dP^n}
=h'\Delta_{n,\theta_0}-\tfrac12h'I_{\theta_0}h+o_{P^n}(1).
\]
At the baseline, regularity and attainment give $\sqrt n(T_n-\theta_0)\rightsquigarrow N_p(0,I_{\theta_0}^{-1})$ under $P^n$.
By parameter regularity and $\dot\psi(g_h)=h$, $\sqrt n(\psi(P^\star_{n,g_h})-\theta_0)\to h$.
Regularity and attainment imply that $\sqrt n(T_n-\psi(P^\star_{n,g_h}))$ converges to $N_p(0,I_{\theta_0}^{-1})$ under $P^\star_{n,g_h}$; Slutsky's theorem therefore gives $\sqrt n(T_n-\theta_0)\rightsquigarrow N_p(h,I_{\theta_0}^{-1})$ under this alternative.
The Fourier--Laplace uniqueness argument in the proof of Corollary \ref{cor:ts_fixed_attainment}, applied to these benchmark alternatives, then yields \eqref{eq:ts_gmm_linearity}.
\hfill$\square$

\section{A Sufficient Condition for Nuisance LAN via Conditional Differentiability in Quadratic Mean}\label{appendix:nuisance_lan}

This section gives sufficient conditions for Assumption \ref{assumption:ts_nuisance_lan}. The conditions specialize Theorem 3.1 of \citet{mcneney2000application} to a conditional likelihood with common conditional support and conditionally centered scores. They allow the conditional law of each observation to depend on the entire observed past.

We use the notation for the moment-preserving nuisance paths in Section \ref{sec:ts_joint_extension}. For each fixed $b\in\mathcal B$, let $\eta_{n,b}=\eta_{1/\sqrt n,b}$ and write $\eta_{n,b}^n$ for its $n$-observation marginal. Set $\mathcal F_i=\sigma(Y_1,\ldots,Y_i)$, with $\mathcal F_0$ trivial. Let $\Lambda_{n,b,i}$ be the Radon--Nikodym derivative of the conditional law of $Y_i$ given $\mathcal F_{i-1}$ under $\eta_{n,b}$ with respect to its conditional law under $P$. By the chain rule, the product of these conditional likelihood ratios is $d\eta_{n,b}^n/dP^n$.

\begin{Assumption}\label{appendix:ass:conditional_scores}
For every fixed $b\in\mathcal B$, the following conditions hold:
\begin{enumerate}
\renewcommand{\labelenumi}{(\roman{enumi})}
\item There are square-integrable, $\mathcal F_i$-measurable scores $\dot\ell_{b,i}$, linear in $b$, such that $E_P[\dot\ell_{b,i}\mid\mathcal F_{i-1}]=0$.
\item For all sufficiently large $n$ and every $1\le i\le n$, the conditional laws defining $\Lambda_{n,b,i}$ are equivalent for $P$-almost every past.
\item The averaged square-root likelihood approximation satisfies
\begin{equation}\label{appendix:eq:conditional_root_approx}
\frac1n\sum_{i=1}^n E_P\left[
\left\{\sqrt n(\sqrt{\Lambda_{n,b,i}}-1)-\tfrac12\dot\ell_{b,i}\right\}^2
\right]\to0.
\end{equation}
\item The conditional and unconditional score variances satisfy
\begin{align}
\frac1n\sum_{i=1}^n E_P[\dot\ell_{b,i}^2\mid\mathcal F_{i-1}]
&\xrightarrow{P}\|b\|_{\mathcal B}^2,\label{appendix:eq:conditional_score_variance}\\
\frac1n\sum_{i=1}^n E_P[\dot\ell_{b,i}^2]
&\to\|b\|_{\mathcal B}^2,\label{appendix:eq:unconditional_score_variance}
\end{align}
\item For every $\epsilon>0$, the Lindeberg condition holds:
\begin{equation}\label{appendix:eq:conditional_score_lindeberg}
\frac1n\sum_{i=1}^nE_P\left[
\dot\ell_{b,i}^2 \mathbf{1}_{\{|\dot\ell_{b,i}|>\epsilon\sqrt n\}}\right]\to0.
\end{equation}
\end{enumerate}
\end{Assumption}

Conditions (iii) and (v) correspond to conditions (3.8) and (3.9) of \citet{mcneney2000application}, while condition (iv) gives the conditional and unconditional second-moment limits. Condition (ii) removes the singular-part contribution for this nuisance likelihood. It does not impose equivalence to a product law or rule out singular components arising later from stationary block concatenation. We retain the predictable-variance requirement in condition (iv) explicitly.

\begin{Lemma}\label{appendix:lemma:conditional_nuisance_lan}
Suppose that Assumption \ref{appendix:ass:conditional_scores} holds. Define
\[
\Delta_{n,\eta}(b)=\frac1{\sqrt n}\sum_{i=1}^n\dot\ell_{b,i}.
\]
Then
\begin{equation}\label{appendix:eq:nuisance_likelihood}
\log\frac{d\eta_{n,b}^n}{dP^n}
=\Delta_{n,\eta}(b)-\frac{1}{2}\|b\|_{\mathcal B}^2+o_{P^n}(1).
\end{equation}
Moreover, for every finite collection $b_1,\ldots,b_s$,
\[
(\Delta_{n,\eta}(b_1),\ldots,\Delta_{n,\eta}(b_s))\rightsquigarrow
N\!\left(0,[\langle b_j,b_k\rangle_{\mathcal B}]_{j,k=1}^s\right).
\]
For every fixed $b$, $\eta_{n,b}^n$ and $P^n$ are mutually absolutely continuous for all sufficiently large $n$; moreover, they are mutually contiguous.
\end{Lemma}

\paragraph{Proof of Lemma \ref{appendix:lemma:conditional_nuisance_lan}.}
We apply Theorem 3.1 of \citet{mcneney2000application} to the conditional likelihood ratios $\Lambda_{n,b,i}$, with sample size $m_n=n$ and conditional scores $\dot\ell_{b,i}$.
The conditional equivalence in Assumption \ref{appendix:ass:conditional_scores} (ii) eliminates the singular-part term in that theorem.
Assumption \ref{appendix:ass:conditional_scores} (iii) gives its averaged square-root approximation, (iv) gives the conditional and unconditional variance limits, and (v) gives its Lindeberg condition.
The conditional centering in (i) supplies the martingale-difference scores.
The theorem therefore yields \eqref{appendix:eq:nuisance_likelihood} and $\Delta_{n,\eta}(b)\rightsquigarrow N(0,\|b\|_{\mathcal B}^2)$.

For a finite collection $b_1,\ldots,b_s$, apply the same argument to every linear combination of their scores.
Cram\'er--Wold and polarization of the squared norm give the stated joint Gaussian limit and covariance matrix.
The likelihood-ratio limit is strictly positive and has expectation one, so Le Cam's first lemma gives contiguity; its strict positivity gives mutual contiguity.
\hfill$\square$

\section{Joint Parameter and Nuisance Likelihoods}\label{appendix:ts_joint_likelihoods}

\begin{Lemma}\label{cell:lem:movingpartition}
Suppose Assumption \ref{assumption:ts_local} holds. Fix $b\in\mathcal B$, and suppose nuisance LAN \eqref{eq:ts_nuisance_lan} and Assumption \ref{assumption:ts_cell_nuisance} hold along $\{\eta_{n,b}\}$. Then the following conclusions hold:
\begin{enumerate}
\renewcommand{\labelenumi}{(\roman{enumi})}
\item Under $\eta_{n,b}$, the baseline finite-partition conclusion of Lemma \ref{cell:lem:partition} holds.
\item For each fixed $h$, the complete-cell substitutions of Lemma \ref{cell:lem:cellsubstitution} hold under this reference.
In particular, they hold for intervals inside blocks of length $an$ for each fixed $a$, although nuisance contiguity is assumed only on length-$n$ experiments.
\end{enumerate}
\end{Lemma}
\paragraph{Proof of Lemma \ref{cell:lem:movingpartition}.}
Fix $b$ and abbreviate $\eta_{n,b}=\eta_n$. In probabilities involving finitely many coordinates, $\eta_n$ also denotes the corresponding finite-dimensional marginal.

(i) Finite-partition limit.
For any two components $m_a,m_c$ of $m$, truncate them at level $T\ge1$.
Applying the bounded-variable inequality \eqref{cell:eq:mixing} to the truncated variables and using the uniform $(2+\delta_b)$-moment bound to control the tails by H\"older's and Markov's inequalities gives
\[
|\operatorname{Cov}_{\eta_n}[m_a(Y_1,\theta_0),m_c(Y_{1+r},\theta_0)]|
\le C_b\left(\bar\alpha_b(r)T^2+T^{-\delta_b}\right).
\]
Taking $T=\bar\alpha_b(r)^{-1/(2+\delta_b)}$ when $\bar\alpha_b(r)>0$ gives
\[
|\operatorname{Cov}_{\eta_n}[m_a(Y_1,\theta_0),m_c(Y_{1+r},\theta_0)]|
\le C_b\,\bar\alpha_b(r)^{\delta_b/(2+\delta_b)}.
\]
The case $\bar\alpha_b(r)=0$ follows by letting $T\to\infty$.
The assumed summability therefore gives a common summable envelope for the lag-covariance entries.
Hence, for every interval $J$,
\[
E_{\eta_n}[\|M_{J,\theta_0}\|^2] \le C_b|J|.
\]
Here $C_b<\infty$ may depend on the fixed direction $b$ and the bounds in Assumption \ref{assumption:ts_cell_nuisance} (i), but not on $n$ or $J$.
By stationarity,
\[
\frac1jE_{\eta_n}[M_{j,\theta_0}M_{j,\theta_0}']
=\Gamma_n(0)+\sum_{r=1}^{j-1}\left(1-\frac rj\right)\{\Gamma_n(r)+\Gamma_n(r)'\},
\]
where $\Gamma_n(r)=E_{\eta_n}[m(Y_1,\theta_0)m(Y_{1+r},\theta_0)']$.
The summable envelope, dominated convergence, and Assumption \ref{assumption:ts_cell_nuisance} (ii) imply that, for every $j_n\to\infty$,
\[
\frac1{j_n}E_{\eta_n}[M_{j_n,\theta_0}M_{j_n,\theta_0}']\to\Sigma_{\theta_0}.
\]
For each scalar Cram\'er--Wold projection, the uniform moment bound supplies the $p$- and $q$-moment conditions in \citet[Theorem~2.1(i)]{liebscher1996central} with $p=2+\delta_b$ and $q=2+\delta_b+\varepsilon_b$, while the mixing condition is exactly $\sum_r\bar\alpha_b(r)^{1-2/p}<\infty$.
Together with the variance convergence above, that theorem yields
\[
\frac{M_{j_n,\theta_0}}{\sqrt{j_n}}\rightsquigarrow N(0,\Sigma_{\theta_0}).
\]
For disjoint intervals $J_{v,n}$ with $|J_{v,n}|/n\to t_v$, the variance bound handles $t_v=0$.
For each $t_v>0$, trim $d_n=\lfloor\sqrt n\rfloor$ observations at each endpoint; the removed sums are negligible by the same bound, and the retained sums have Gaussian limits by the CLT above.
The common mixing envelope makes the retained sums asymptotically independent, proving the finite-partition conclusion.

(ii) Complete-cell substitutions.
For each fixed $h$, the full length-$n$ expansion in part (iii) of Assumption \ref{assumption:ts_local} transfers by contiguity.
Stationarity translates it to any complete length-$n$ cell, and a finite union bound covers the fixed number of cells.
For a final extra observation, part (iv) of Assumption \ref{assumption:ts_local} gives $m(Y_1,\theta_n)/\sqrt n=o_P(1)$, which transfers to $\eta_n^n$ by contiguity.
For the baseline moment, Assumption \ref{assumption:ts_cell_nuisance} (i) and Markov's inequality directly give $m(Y_1,\theta_0)/\sqrt n=o_{\eta_n}(1)$.
Stationarity translates both bounds to the final site.
Thus the complete-cell replacement errors vanish under $\eta_{n,b}$, including for length $n+1$.
The bounded-multiplier argument in the proof of Lemma \ref{cell:lem:cellsubstitution} then applies under this reference.
This proves the substitutions for blocks of lengths $n$, $an$, and $an+1$ for each fixed $a$.
\hfill$\square$

\paragraph{Proof of Lemma \ref{lemma:ts_orthogonality}.}
For each fixed nuisance direction $b$, part (i) of Lemma \ref{cell:lem:movingpartition} gives the finite-partition Gaussian limit for normalized moment sums under $\eta_{n,b}$.
For a finite collection $b_1,\ldots,b_s$, write
\[
\Delta_{n,\eta}=(\Delta_{n,\eta}(b_1),\ldots,\Delta_{n,\eta}(b_s))',\qquad
C=[\langle b_j,b_k\rangle_{\mathcal B}]_{j,k=1}^s.
\]
The baseline CLT and nuisance LAN imply tightness of $(M_{n,\theta_0}/\sqrt n, \Delta_{n,\eta})$ under $P^n$.
Along a convergent subsequence, let $(Z,\Delta)$ be its joint limit, with marginal distributions $Z\sim N(0,\Sigma_{\theta_0})$ and $\Delta\sim N(0,C)$.
For $a\in\mathbb R^s$, set $b_a=\sum_{j=1}^s a_jb_j$.
Linearity of the central sequences gives
\[
\left(\frac{M_{n,\theta_0}}{\sqrt{n}},\Delta_{n,\eta}, \log\frac{d\eta_{n,b_a}^n}{dP^n}\right)
\rightsquigarrow
\left(Z, \Delta, a'\Delta-\frac{1}{2}a'Ca\right).
\]
Le Cam's first and third lemmas and Lemma \ref{cell:lem:movingpartition}(i) imply
\[
E[f(Z)e^{a'\Delta-\frac{1}{2}a'Ca}]=E[f(Z)]
\]
for every bounded continuous $f$.
Take $f(z)=\min\{e^{v'z},R\}$ and let $R\to\infty$ to obtain
\[
E[e^{v'Z+a'\Delta}]
=\exp\left(\frac{1}{2}v'\Sigma_{\theta_0}v+\frac{1}{2}a'Ca\right).
\]
This identifies the joint Gaussian law with independent blocks.
Every convergent subsequence has this limit, proving convergence of the full sequence.
\hfill$\square$

\paragraph{Proof of Lemma \ref{lemma:ts_short_joint_lan}.}
Fix $(h,b)$ with $h\ne0$. In the finite-stage block-projection argument, replace $P^k$ by $\eta_{n,b}^k$ as the reference law in \eqref{cell:eq:D} and \eqref{cell:eq:Q}.
Use $d_n=\lfloor\sqrt n\rfloor$ for trimming.
The common mixing envelope and Lemma \ref{cell:lem:movingpartition} give the negligible trimming cost, the baseline finite-partition Gaussian limits, and the complete-cell substitutions.
The product-kernel proof of Lemma \ref{cell:lem:decouple} uses only the bounded mixing inequality under this reference law.
Assumption \ref{assumption:ts_cell_nuisance}(iii) supplies the required individual-moment integrability under $\eta_{n,b}$ for the cutoff projections. Thus Lemma \ref{cell:lem:root} and Lemma \ref{cell:lem:interior} hold with the same Gaussian limits.
For each fixed pair, choose direction-specific thresholds $N_j(h,b)$ as in the diagonal argument of Theorem \ref{thm:ts_fixed_reference}.
The resulting short laws satisfy
\begin{equation*}
\log\frac{dQ_{n,h,b}}{d\eta_{n,b}^n}
=h'\Delta_{n,\theta_0}-\frac{1}{2}h'I_{\theta_0}h+o_{\eta_{n,b}^n}(1).
\end{equation*}
Nuisance LAN gives mutual contiguity of $\eta_{n,b}^n$ and $P^n$, so the remainder is also $o_{P^n}(1)$.

By Lemma \ref{lemma:ts_orthogonality}, for every finite collection of nuisance directions, the normalized moment sum and nuisance central sequences converge jointly to independent Gaussian limits. Since $\Delta_{n,\theta_0}=-G_0'\Sigma_{\theta_0}^{-1}M_{n,\theta_0}/\sqrt n$, the parameter score is a linear transform of the normalized moment sum. Thus the joint score limit has zero parameter--nuisance cross-covariance and the stated information matrix.

Adding \eqref{eq:ts_nuisance_lan} to the short likelihood expansion gives joint LAN for $Q_{n,h,b}$ relative to $P^n$.
Its likelihood limit is positive with mean one, so $Q_{n,h,b}$ and $P^n$ are mutually contiguous.
For $h=0$, the asserted expansion is nuisance LAN because $Q_{n,0,b}=\eta_{n,b}^n$.
For any finite set of directions, the remainders vanish jointly by a finite union bound.
\hfill$\square$

\paragraph{Proof of Proposition \ref{prop:ts_stationary_lan}.}
Fix $(h,b)$. If $h=0$, set $Q_{n,0,b}=\eta_{n,b}^n$ and $P_{n,(0,b)}=Q_{n,0,b}$; the assertions follow from \eqref{eq:ts_nuisance_lan}. Suppose $h\ne0$. By Lemma \ref{lemma:ts_short_joint_lan} and \eqref{eq:ts_nuisance_lan}, $Q_{n,h,b}$ and $P^n$ are mutually contiguous. The parameter-only likelihood expansion relative to $\eta_{n,b}^n$, obtained by subtracting \eqref{eq:ts_nuisance_lan} from the joint expansion in Lemma \ref{lemma:ts_short_joint_lan}, is the input to the moving-reference cell argument below.

For fixed $a\ge2$ and $K>0$, the moving-reference versions of Lemmas \ref{cell:lem:root} and \ref{cell:lem:interior}, established in the proof of Lemma \ref{lemma:ts_short_joint_lan}, yield
\[
\limsup_{n\to\infty}\max_{k\in\{an,an+1\}}\max_{1\le r\le k-n+1}
\left\|(Q_{k,n,h,b}^{K})^{r:r+n-1}-Q_{n,h,b}^{K}\right\|_{\mathrm{TV}}
\le \varepsilon_K,
\]
where $\varepsilon_K\to0$ as $K\to\infty$. Choose a diagonal sequence as in the proof of Theorem \ref{thm:ts_fixed_reference}: for stage $j$, take $a=j$ and $K=j^2$, and choose an increasing threshold $N_j(h,b)$ large enough that the projections exist, the displayed discrepancy is at most $\varepsilon_{j^2}+1/j$, and the short-block likelihood approximation error is at most $1/j$. For $N_j(h,b)\le n<N_{j+1}(h,b)$, set $a_n=j$, $K_n=j^2$, and $q_n=na_n$. Then $a_n\to\infty$, $q_n/n\to\infty$, and the average interior discrepancy $\delta_n$ in \eqref{eq:ts_stationarization_interior_stability} is bounded by $\varepsilon_{K_n}+1/a_n\to0$.

The first-order conditions for the two long-block projections give exact zero moments at $\theta_n$. Their individual moments are integrable because their densities relative to $\eta_{n,b}^{q_n}$ and $\eta_{n,b}^{q_n+1}$ are bounded and Assumption \ref{assumption:ts_cell_nuisance} (iii) gives integrability at $\theta_n$. Lemma \ref{lemma:ts_stationarization} therefore gives the stationary regenerative process $R_{n,h,b}$ with the exact moment restriction. Apply Theorem \ref{thm:stationarization_transfer} with target law $Q_{n,h,b}$ and the cycle laws just constructed. Its likelihood-ratio comparison shows that the log likelihood of the absolutely continuous part of $P_{n,g}$ differs from that of $Q_{n,h,b}$ by $o_{P^n}(1)$. Combining this comparison with the short-block LAN expansion in Lemma \ref{lemma:ts_short_joint_lan} gives \eqref{eq:ts_joint_lan}.

The singular-mass bound follows from \eqref{eq:ts_join_probability}: only windows crossing a regenerative join can be singular, while all interior-window laws are absolutely continuous relative to $P^n$ because $\eta_{n,b}^n$ and $P^n$ are mutually absolutely continuous. For any finite collection of directions, the likelihood expansions and Gaussian limits hold jointly by Lemma \ref{lemma:ts_short_joint_lan} and a finite union bound. 
Strong mixing follows from Lemma \ref{lemma:ts_stationarization} for $h\ne0$ (indeed with geometric rate) and, for $h=0$, from Assumption \ref{assumption:ts_cell_nuisance}(i), which gives $\alpha_{\eta_{n,b}}(r)\le\bar\alpha_b(r)$ with $\sum_r\bar\alpha_b(r)^{\delta_b/(2+\delta_b)}<\infty$.
\hfill$\square$

\section{Detailed Construction for the Overidentified Dependence Example}\label{appendix:example_details}

This appendix verifies Assumptions \ref{assumption:ts_nuisance_lan} and \ref{assumption:ts_cell_nuisance} for the Markov nuisance paths in Section \ref{sec:examples}. It then constructs direct stationary joint parameter--nuisance alternatives and verifies conditions (a)--(c) of Definition \ref{def:ts_mc_lan_family}. For condition (d), it verifies the primitive conditions in Assumption \ref{assumption:ts_mc_iv_primitive} and applies Proposition \ref{prop:ts_mc_condition_iv}.

The centering restrictions defining $\mathcal B$ are given in \eqref{eq:ts_b_centering1}--\eqref{eq:ts_b_centering2}.
The space is infinite-dimensional because $b_j(x,y)=\sin(j\pi(x-\theta_0))\sin(j\pi(y-\theta_0))$, $j\ge1$, are linearly independent members. For fixed $b\in\mathcal B$, set $\eta_{n,b}=\eta_{1/\sqrt n,b}$. Using $s_b$ and $\Delta_{n,\eta}(b)$ from Section \ref{sec:examples}, the nuisance likelihood is
\[
\log\frac{d\eta_{n,b}^n}{dP^n}
=\sum_{i=2}^n\log \left(1+\frac{s_b(Y_{i-1},Y_i)}{\sqrt{n}} \right)
=\Delta_{n,\eta}(b)-\frac{1}{2}\|b\|_{\mathcal B}^2 + o_{P^n}(1).
\]
The transition scores are bounded martingale differences. Their predictable cross-variances converge to $\langle b,\widetilde b\rangle_{\mathcal B}$ by the ergodic law of large numbers, and the Lindeberg condition is immediate. The martingale CLT therefore verifies Assumption \ref{assumption:ts_nuisance_lan}.

To verify Assumption \ref{assumption:ts_cell_nuisance}, note first that the common Doeblin minorization gives a uniform geometric mixing bound, while the invariant marginal is $\pi_{\theta_0}$ and the moment function is bounded on the compact state space. Thus condition (i) holds. For condition (ii), write $\Gamma_{n,b}(k)=E_{\eta_{n,b}}[m(Y_1,\theta_0)m(Y_{1+k},\theta_0)']$. The common mixing and moment bounds imply that, for some $C<\infty$ and $\gamma\in(0,1)$,
\[
\|\Gamma_{n,b}(k)\|\le C\gamma^k
\]
uniformly over sufficiently large $n$ and all $k\ge0$. For each fixed $k$, convergence of $K_{1/\sqrt n,b}$ to the baseline kernel gives $\Gamma_{n,b}(k)\to\Gamma_0(k)$, where $\Gamma_0(k)=E_P[m(Y_1,\theta_0)m(Y_{1+k},\theta_0)']$. By stationarity,
\[
\frac1nE_{\eta_{n,b}}[M_{n,\theta_0}M_{n,\theta_0}']
=\Gamma_{n,b}(0)+\sum_{k=1}^{n-1}\left(1-\frac kn\right)\{\Gamma_{n,b}(k)+\Gamma_{n,b}(k)'\}.
\]
To show convergence, fix $q$ and split the finite sum at lag $q$. The terms with $k\le q$ converge to their baseline counterparts because $\Gamma_{n,b}(k)\to\Gamma_0(k)$ and $1-k/n\to1$. The remaining terms satisfy
\begin{align*}
&\left\|\sum_{k=q+1}^{n-1}\left(1-\frac kn\right)\{\Gamma_{n,b}(k)+\Gamma_{n,b}(k)'\}\right\|
\le 2C\sum_{k=q+1}^\infty\gamma^k, \\
&\left\|\sum_{k=q+1}^{\infty}\{\Gamma_0(k)+\Gamma_0(k)'\}\right\|
\le 2C\sum_{k=q+1}^\infty\gamma^k.
\end{align*}
These bounds vanish as $q\to\infty$, uniformly in $n$. Thus, taking $n\to\infty$ for fixed $q$ and then $q\to\infty$ gives
\[
\frac1nE_{\eta_{n,b}}[M_{n,\theta_0}M_{n,\theta_0}']
\longrightarrow\Gamma_0(0)+\sum_{k=1}^\infty\{\Gamma_0(k)+\Gamma_0(k)'\}=\Sigma_{\theta_0}.
\]
Finally, condition (iii) follows from compactness of the state space and boundedness of $m(y,\theta)$ for $\theta$ in a neighborhood of $\theta_0$. 

The nuisance path verified above is exactly the first stage of the joint alternatives. For each fixed $b$, set $t_n=1/\sqrt n$; then $\eta_{n,b}=\eta_{t_n,b}$, whose transition kernel is $K_{t_n,b}$. The LAN and mixing properties just established therefore apply to the reference law for the construction below. For a parameter direction $h$, we next apply a Doob transform to $K_{t_n,b}$, choosing its multiplier so that the resulting stationary law satisfies the moment restriction at $\theta_n=\theta_0+h/\sqrt n$. When $h=0$, the multiplier is zero and the law remains $\eta_{n,b}$. The operator below implements this second step. We verify that the resulting stationary family belongs to $\mathfrak M_{\mathrm{MC}}(P)$ by checking the conditions of Definition \ref{def:ts_mc_lan_family}.

Fix $b\in\mathcal B$ and, for $t$ near zero and $\lambda\in\mathbb R^2$ near zero, define the positive operator
\[
(\mathcal T_{t,b,\lambda}v)(x)
=\int e^{\lambda'm_0(y)}v(y)K_{t,b}(x,dy),
\qquad m_0(y):=m(y,\theta_0)=\bigl(y-\theta_0,(y-\theta_0)^3\bigr)'.
\]
Let $\kappa_{t,b,\lambda}$ be its leading eigenvalue, $r_{t,b,\lambda}$ a positive right eigenfunction, and $\nu_{t,b,\lambda}$ a positive left eigenmeasure, normalized so that $\pi_{\theta_0}(r_{t,b,\lambda})=1$ and $\nu_{t,b,\lambda}(r_{t,b,\lambda})=1$. The corresponding Doob transform is the Markov kernel
\begin{equation}\label{appendix:eq:ts_example_doob_kernel}
K^*_{t,b,\lambda}(x,dy)
=\frac{e^{\lambda'm_0(y)}r_{t,b,\lambda}(y)}
{\kappa_{t,b,\lambda}r_{t,b,\lambda}(x)}
K_{t,b}(x,dy),
\end{equation}
with invariant law $\varpi_{t,b,\lambda}(dy)=r_{t,b,\lambda}(y)\nu_{t,b,\lambda}(dy)$. On the Banach space of bounded measurable functions on $[\theta_0-1,\theta_0+1]$ with the supremum norm, the Doeblin minorization makes the eigenvalue $1$ of $K_{0,b}$ simple and isolated. Standard operator perturbation therefore gives smooth dependence of $\kappa_{t,b,\lambda}$, $r_{t,b,\lambda}$ in the supremum norm, and $\nu_{t,b,\lambda}$ in total variation near $(t,\lambda)=(0,0)$. The transformed kernels also have a common Doeblin lower bound for all sufficiently small $(t,\lambda)$.

At $\lambda=0$, $r_{t,b,0}\equiv1$ and $\varpi_{t,b,0}=\pi_{\theta_0}$. Uniform smoothness of the kernel densities and eigenobjects, together with the common Doeblin bound, gives $d\varpi_{t,b,\lambda}/d\pi_{\theta_0}=1+O(\|\lambda \|)$ uniformly for small $t,\lambda$. Let $\widetilde P_{t,b,\lambda}^n$ denote the stationary $n$-sample law generated by $K^*_{t,b,\lambda}$. Since $\eta_{t,b}$ and $\widetilde P_{t,b,\lambda}$ are stationary Markov laws with initial marginals $\pi_{\theta_0}$ and $\varpi_{t,b,\lambda}$, respectively, their likelihood ratio factors as
\[
\frac{d\widetilde P_{t,b,\lambda}^n}{d\eta_{t,b}^n}(Y_{1:n})
=\frac{d\varpi_{t,b,\lambda}}{d\pi_{\theta_0}}(Y_1)
\prod_{i=2}^n\frac{dK^*_{t,b,\lambda}(Y_{i-1},\cdot)}{dK_{t,b}(Y_{i-1},\cdot)}(Y_i).
\]
By the definition of the Doob transform,
\[
\frac{dK^*_{t,b,\lambda}(x,\cdot)}{dK_{t,b}(x,\cdot)}(y)
=\frac{e^{\lambda'm_0(y)}r_{t,b,\lambda}(y)}{\kappa_{t,b,\lambda}r_{t,b,\lambda}(x)}.
\]
Substituting this transition ratio into the product yields
\[
\log\frac{d\widetilde P_{t,b,\lambda}^n}{d\eta_{t,b}^n}
=\log\frac{d\varpi_{t,b,\lambda}}{d\pi_{\theta_0}}(Y_1)
+\lambda'\sum_{i=2}^nm_0(Y_i)-(n-1)\log\kappa_{t,b,\lambda}
+\log r_{t,b,\lambda}(Y_n)-\log r_{t,b,\lambda}(Y_1).
\]
Write $q_{t,b,\lambda}(y)=d\varpi_{t,b,\lambda}/d\pi_{\theta_0}(y)$. Since $q_{t,b,0}(y)=r_{t,b,0}(y)=1$ and both are uniformly differentiable in $\lambda$ near zero, for a constant $C$ independent of small $t$,
\[
\|q_{t,b,\lambda}-1\|_\infty+\|r_{t,b,\lambda}-1\|_\infty\le C \|\lambda \|.
\]
For sufficiently small $\|\lambda \|$, both functions therefore take values in $[1/2,3/2]$. Since $|\log x|\le2|x-1|$ on this interval,
\[
\sup_y\left|\log\frac{d\varpi_{t,b,\lambda}}{d\pi_{\theta_0}}(y)\right| + 2 \|\log r_{t,b,\lambda}\|_\infty \le 4 C\|\lambda \|.
\]
For local choices $t,\lambda=O(1/\sqrt n)$, the sum of these two boundary terms is $O(1/\sqrt n)=o(1)$ uniformly in the sample. Hence
\[
\log\frac{d\widetilde P_{t,b,\lambda}^n}{d\eta_{t,b}^n}
=\lambda'\sum_{i=2}^n m_0(Y_i)-(n-1)\log\kappa_{t,b,\lambda}+o_{P^n}(1).
\]
Set $\Phi_b(t,\lambda,\theta)=E_{\varpi_{t,b,\lambda}}[m(Y_1,\theta)]$. At $\lambda=0$, the transformed law is $\eta_{t,b}$, whose invariant marginal is $\pi_{\theta_0}$, so $\Phi_b(t,0,\theta_0)=0$. At $(t,\lambda,\theta)=(0,0,\theta_0)$,
\[
\left.\frac{\partial\Phi_b(0,0,\theta)}{\partial\theta'}\right|_{\theta=\theta_0}=G_0,
\qquad \left.\frac{\partial\Phi_b(0,\lambda,\theta_0)}{\partial\lambda'}\right|_{\lambda=0}=\Sigma_{\theta_0}.
\]
The second identity follows by differentiating the leading eigenvalue: the Hessian of $\log\kappa_{0,0,\lambda}$ at zero is the long-run covariance of $m_0(Y_i)$, namely $\Sigma_{\theta_0}$. Since this matrix is nonsingular, the implicit-function theorem gives a smooth $\lambda_b(t,\theta)$ near $(0,\theta_0)$ such that
\[
\Phi_b(t,\lambda_b(t,\theta),\theta)=0,\qquad \lambda_b(t,\theta_0)=0.
\]
For $t_n=1/\sqrt n$ and $\theta_n=\theta_0+h/\sqrt n$, let $\lambda_n:=\lambda_b(t_n,\theta_n)$. The implicit-function expansion then gives
\begin{equation}\label{appendix:eq:ts_example_lambda_expansion}
\lambda_n=-\Sigma_{\theta_0}^{-1}G_0h/\sqrt n+o(1/\sqrt n).
\end{equation}
For all sufficiently large $n$, define $\widetilde P_{n,h,b}$ as the stationary Markov law with invariant distribution $\varpi_{t_n,b,\lambda_n}$ and transition kernel $K^*_{t_n,b,\lambda_n}$. Thus, its $n$-observation marginal is
\[
\widetilde P_{n,h,b}^n(dy_{1:n})
=\varpi_{t_n,b,\lambda_n}(dy_1)\prod_{i=2}^nK^*_{t_n,b,\lambda_n}(y_{i-1},dy_i).
\]
Its moments are exactly zero at $\theta_n$ by construction. To expand the likelihood relative to $\eta_{n,b}^n$, note first that for every $t$ the operator $\mathcal T_{t,b,0}=K_{t,b}$ is a Markov kernel, so $\kappa_{t,b,0}=1$. Moreover,
\[
\left.\frac{\partial}{\partial\lambda}\log\kappa_{t,b,\lambda}\right|_{\lambda=0}
=E_{\pi_{\theta_0}}[m_0(Y_1)]=0,
\]
since $\pi_{\theta_0}$ is invariant under $K_{t,b}$ and $m_0$ is centered under $\pi_{\theta_0}$. Thus, Taylor expansion in $\lambda$ at fixed $t$ has no constant or linear term. Smoothness of the eigenvalue gives continuity of its Hessian, whose value at $(t,\lambda)=(0,0)$ is $\Sigma_{\theta_0}$. Since $t_n\to0$ and $\lambda_n=O(1/\sqrt n)$, the Hessian along the Taylor expansion converges to $\Sigma_{\theta_0}$. This fixed-$t$ expansion also shows why no pure-$t$ or mixed $t$--$\lambda$ terms contribute. This yields
\[
\log\kappa_{t_n,b,\lambda_n}=\frac{1}{2}\lambda_n'\Sigma_{\theta_0}\lambda_n+o(n^{-1}).
\]
Using the likelihood expansion above, we therefore obtain
\[
\log\frac{d\widetilde P_{n,h,b}^n}{d\eta_{n,b}^n}
=\lambda_n'M_{n,\theta_0}-n\log\kappa_{t_n,b,\lambda_n}+o_{P^n}(1).
\]
Combining these expansions with \eqref{appendix:eq:ts_example_lambda_expansion} and nuisance LAN gives
\[
\log\frac{d\widetilde P_{n,h,b}^n}{dP^n}
=h'\Delta_{n,\theta_0}+\Delta_{n,\eta}(b)
-\frac{1}{2}h'I_{\theta_0}h - \frac{1}{2} \|b\|_{\mathcal B}^2+o_{P^n}(1).
\]
The first moment identifies the root uniquely, so $\psi(\widetilde P_{n,h,b})=\theta_n$ and $\dot\psi(h,b)=h$. The expansion holds jointly for every finite collection of fixed directions, and Lemma \ref{lemma:ts_orthogonality} supplies the joint Gaussian limits needed for condition (c). Thus conditions (a)--(c) hold for this family.

For condition (d), take a zero-derivative direction $(0,b)$, so $h=0$. Then $\lambda_b(t,\theta_0)=0$ and the corresponding law is $\eta_{n,b}$, which preserves $\pi_{\theta_0}$ and satisfies the moment restrictions exactly at $\theta_0$. Nuisance LAN gives mutual contiguity; the common Doeblin bound and bounded smooth moments verify the remaining conditions in Assumption \ref{assumption:ts_mc_iv_primitive}. Proposition \ref{prop:ts_mc_condition_iv} therefore gives condition (d).

\end{document}